\documentclass[10pt, journal]{IEEEtran}
\usepackage{cite}
\usepackage{amsmath,amssymb,amsfonts,amsthm}
\usepackage{bm}
\usepackage{graphicx}
\usepackage{algorithm}
\usepackage{algpseudocode}
\usepackage{booktabs}
\usepackage{epstopdf}
\usepackage{float}
\usepackage{xcolor}
\usepackage{color}
\usepackage{comment}
\usepackage{subcaption}

\newtheorem{proposition}{Proposition}
\newtheorem{corollary}{Corollary}
\newtheorem{remark}{Remark}
\newtheorem{lemma}{Lemma}

\newcommand{\diag}{\operatorname{diag}}
\newcommand{\vvec}{\operatorname{vec}}
\newcommand{\A}{\mathbf{A}}
\newcommand{\Sset}{\mathcal{S}}
\newcommand{\Gset}{\mathcal{G}}
\newcommand{\Bset}{\mathcal{B}}
\newcommand{\Eset}{\mathcal{E}}

\begin{document}

\title{Reference Signal Pattern Design for Multi-Target Sensing in OFDM ISAC Systems}

\author{Meesam Jafri, \textit{Graduate Member, IEEE,} Marina Petrova, \textit{Member, IEEE,}  and Emil Bj\"ornson, \textit{Fellow, IEEE} 
\thanks{Meesam Jafri and Emil Bj\"ornson are with the Department
of Communication Systems, KTH Royal Institute of Technology, 100 44
Stockholm, Sweden (email: meesam, emilbjo)@kth.se. Marina Petrova is with KTH and the Chair of Mobile Communications and Computing, RWTH Aachen University, 52056 Aachen, Germany (email: petrovam@kth.se, petrova@mcc.rwth-aachen.de).
}
}

\maketitle

\begin{abstract}
This paper proposes a reference signal (RS) pattern-design framework for multi-target sensing in OFDM-based ISAC systems. To begin with, we formulate a sparse delay–Doppler sensing model and prove that the mutual coherence of the sensing dictionary equals the normalized peak sidelobe of the two-dimensional RS-pattern spectrum. Furthermore, it is shown that the integrated sidelobe energy remains identical for all patterns occupying the same number of resource elements, motivating a peak-sidelobe minimization criterion. 
Next, towards designing the RS pattern, maximum RS-spacing constraints are imposed along the time and frequency (TF) dimensions to limit RS-free intervals over the TF grid. Towards this, a two-stage initialization procedure is developed, wherein an initial RS set first satisfies the spacing constraints, followed by minimum-redundancy augmentation to achieve the RS density. Subsequently, a simulated annealing based RE exchange procedure is employed to refine the pattern, with incremental spectrum updates avoiding the construction of the complete sensing dictionary. Next, a sparse Bayesian learning framework is employed for target parameter estimation by exploiting the sparsity of the sensing scene. Finally, our simulation results demonstrate that the proposed RS pattern achieves lower mutual coherence than DMRS3, suppresses grating lobes, and reduces ambiguity sidelobes, thus improving the probability of detecting weak targets in the presence of strong targets.
\end{abstract}


\section{Introduction}
\label{sec:intro}
Integrated sensing and communication (ISAC) is expected to play a crucial role in expanding the features of future wireless networks by enabling communication infrastructure to simultaneously perform radar sensing \cite{gonzalez2024integrated}. The reuse of the same spectrum, waveform, and hardware platform for both functions can substantially improve spectral and energy efficiency while reducing the cost and complexity associated with deploying a separate sensing network \cite{liu2018toward, liu2020joint}. ISAC is attractive for many applications, particularly intelligent transportation, industrial monitoring, autonomous systems, and the detection and tracking of airborne objects.

Orthogonal frequency-division multiplexing (OFDM) remains a natural waveform for realizing ISAC as it is already employed in 5G New Radio (NR) and is expected to remain an important waveform for beyond-5G (B5G) and 6G systems \cite{wei2023waveform, kumar2026amalgamated}. Due to its robustness to multipath propagation and frequency-selective fading, together with its flexible time-frequency (TF) resource allocation, OFDM is well suited to both communication and sensing applications. However, unlike a dedicated radar waveform, the data-bearing symbols of a communication-centric OFDM signal are not necessarily known a priori at the sensing receiver and cannot always be directly exploited for sensing.
This motivates the use of reference signals (RSs) for sensing, wherein transmitted symbols and resource-element (RE) locations are predefined and known to the receiver. In addition to their communication functions, suitably configured RSs can provide sensing-favorable correlation properties and enable reliable target detection and parameter estimation \cite{nataraja2024integrated}.
Several RSs have been defined in 5G NR, such as positioning reference signal (PRS), demodulation reference signal (DMRS), and channel state information reference signal (CSI-RS), addressing different objectives \cite{3gpp_ts_38_211_v16_5_0, dahlman20205g}. Moreover, employing these RSs for sensing leads to low hardware costs, easy implementation, and low computational complexity. Thus, significant interest has emerged in exploiting the 5G NR RSs for ISAC \cite{zhao2023reference}.

However, the existing 5G NR RSs are primarily designed to support communication, positioning, and channel estimation rather than radar sensing. For example, the regular and periodic placement of DMRS results in sparse sampling over the TF grid, which introduces DD aliasing. The resulting grating lobes appear as ambiguity replicas in the range-Doppler (RD) map that can be comparable in magnitude to the true target response. Similarly, the comb-type structure of PRS produces structured sidelobes and delay-Doppler (DD) ambiguities depending on its configuration. CSI-RS is mainly designed for channel measurement and beam management, and its pattern does not provide sufficient sensing accuracy when used directly for target detection. These limitations become significant in multi-target scenarios, where strong sidelobes mask weak targets, leading to false detections. This motivates the design of RS patterns for enhanced sensing accuracy in multi-target scenarios by optimizing the placement of RS resources across the OFDM TF grid while preserving RS density and communication resource constraints.

\subsection{Literature Review}
Several studies have established the feasibility of sensing with standardized 5G NR RSs. Wei et al. \cite{9921271} developed a PRS-based framework for range and velocity estimation and derived the Crámer-Rao lower bounds (CRLBs) to characterize the achievable sensing performance. The proposed framework therein demonstrates that PRS is attractive for sensing owing to its relatively rich and flexible TF resource allocation. As a further development, the DMRS-based framework in \cite{wei20235g} characterizes range and velocity resolution, unambiguous sensing intervals, and estimation bounds using RSs already employed for channel estimation. More recently, Blandino et al. in \cite{blandino2025detecting} demonstrated the feasibility of PRS-based detection and localization of airborne targets under realistic 3GPP propagation and clutter conditions. The results further establish the potential of the existing 5G infrastructure for sensing.

A key limitation of directly exploiting these RSs is that their sparse and discontinuous TF allocation can significantly affect the resulting RD map. To overcome this problem, Özbay et al. \cite{ozbay2024empowering} employed the two-dimensional (2D) complex approximate message passing (2D-CAMP) algorithm for PRS-based sensing. The proposed compressed sensing framework improves noise robustness and the separation of closely spaced targets compared with the conventional periodogram. However, the PRS pattern remains unchanged, and the sensing performance is still governed by the inherent structure of the standardized RS allocation. As a further development, authors in \cite{wei2024multiple} jointly employed PRS, DMRS, and CSI-RS for sensing. The complementary allocation of these RSs provides more continuous observations over the TF grid and consequently improves the sensing accuracy and unambiguous range and velocity. However, jointly utilizing multiple RSs increases the sensing resource occupation and requires careful coordination with the data-bearing REs.

The ambiguity introduced by the periodic allocation of PRS has also received considerable attention. The authors in \cite{khosroshahi2024leveraging} jointly exploited PRS and the DMRS embedded within PDSCH to distinguish the actual target peaks from range ambiguities generated by the PRS comb structure. A resource allocation problem between PRS and PDSCH was formulated to balance the sensing and communication requirements. Along similar lines, Khosroshahi et al. in \cite{khosroshahi2024doppler} employed DMRS together with PRS to resolve Doppler ambiguities while preserving a larger detectable Doppler interval. As a further development, the same authors considered the superposition of PRS and PDSCH to enhance the spectral efficiency and introduced interference cancellation for data detection, while again exploiting DMRS to suppress the ghost targets \cite{khosroshahi2025superposition}. These schemes provide effective means of eliminating the ambiguities associated with standardized RSs. However, these approaches address ambiguity through additional RS observations and signal processing techniques, while the TF pattern responsible for generating the ambiguity remains unchanged.

A different approach was considered in \cite{emadi2024enhanced}, where PRS was designed and processed in the DD domain using an OTFS-based framework. The proposed PRS-OTFS scheme improves the robustness of time-of-arrival estimation under high-Doppler conditions. However, the primary objective therein is positioning, and the approach requires DD-domain processing rather than optimizing the RS allocation over the conventional OFDM TF grid. More recently, Wang et al. in \cite{wang2025sensing} directly considered the design of sensing-oriented RS locations for multi-target detection. The proposed approach optimizes the RE allocation, particularly the spacing of the RS-bearing OFDM symbols, and employs CAMP to reconstruct the RD map. The resulting allocation reduces the aliasing level and improves the probability of detecting weak targets compared with the standardized DMRS pattern. However, the proposed design therein controls the temporal distribution of the RSs through a weighted allocation criterion, rather than directly characterizing and optimizing the complete 2D ambiguity structure induced by the RS pattern.

Existing studies demonstrate the feasibility of employing the existing 5G NR RSs for sensing and provide different approaches to improve their sensing performance. However, the periodic and structured allocation of the standardized RSs generates pronounced ambiguity sidelobes in the RD domain. This becomes particularly important in multi-target scenarios, where the sidelobes generated by a strong target can mask a nearby weak target and result in false detections. Moreover, improving the reconstruction algorithm alone cannot completely overcome an unfavorable sensing pattern, since the quality of the observations is inherently determined by the locations of the active RS REs. Thus, it is desirable to design the RS pattern itself to directly account for its 2D DD ambiguity characteristics while simultaneously satisfying the RS density and practical TF coverage requirements. Table \ref{tab_lit_rev} boldly and explicitly contrasts our contributions to the literature, which are briefly described next.
\begin{table*}[t!]
    \centering
    \caption{Contrasting our contribution to the existing literature}
\label{tab_lit_rev}
\begin{tabular}{|l|c|c|c|c|c|c|c|c|c|}
    \hline
 Features & \cite{9921271} & \cite{wei20235g} & \cite{ozbay2024empowering}  &  \cite{wei2024multiple} &
\cite{khosroshahi2024doppler} & \cite{khosroshahi2025superposition} & \cite{emadi2024enhanced} & \cite{wang2025sensing}  &
Proposed Work \\ [0.5ex]

\hline
Sensing with RS & \checkmark & \checkmark & \checkmark & \checkmark & \checkmark & \checkmark & \checkmark &
\checkmark & \checkmark\\
\hline
Multi-target scenario &  &  &  &  &  &  &  & \checkmark &   \checkmark\\
\hline
RS pattern design & &  &  &  &   &  &  & \checkmark & \checkmark \\
\hline
Sparse estimation &  & \checkmark &  &  &  & \checkmark &  & \checkmark &
   \checkmark \\
\hline
Exact pattern-spectrum–coherence equivalence &  &   &  &  &  &  &  &   & \checkmark\\
\hline
%Robust design &  &  &  &  &  &   &  &  &  & & \checkmark\\
%\hline
\end{tabular}
\end{table*}
\subsection{Contributions}
The main contributions of this work are as follows.
\begin{itemize}
    \item We formulate a sparse DD sensing model for OFDM-based ISAC systems and characterize the dependence of the sensing dictionary on the RS allocation. For a DFT-aligned DD grid and constant-modulus RS symbols, we prove that the mutual coherence equals the normalized peak sidelobe of the 2D RS-pattern spectrum. Furthermore, the integrated sidelobe energy is shown to remain identical for all patterns occupying the same number of REs.
    \item Next, we formulate the RS pattern-design problem as the minimization of the largest normalized nonzero-offset spectral magnitude. Maximum RS-spacing constraints are imposed along the TF dimensions to limit RS-free intervals, including the unsampled margins at the TF grid boundaries.
    \item Towards this, a two-stage initialization procedure is developed, wherein an initial RS set satisfies the spacing constraints, followed by minimum-redundancy augmentation that limits repeated cyclic TF differences. Subsequently, a simulated annealing (SA)-based RE exchange procedure is developed to refine the pattern while preserving the RS cardinality and spacing constraints. Incremental spectrum updates enable each RE exchange to be evaluated without constructing the complete sensing dictionary.
    \item Finally, a sparse Bayesian learning (SBL) framework is employed for sparse target parameter estimation using the designed RS pattern. Our simulation results demonstrate that the optimized pattern results in lower mutual coherence than DMRS3, suppression of grating lobes, and reduced ambiguity sidelobes. The proposed pattern improves weak-target detection in the presence of strong targets and reduces the RCS coefficient estimation NMSE compared with DMRS3 and random patterns at the same RS density.
\end{itemize}
\subsection{Notations} 
Vectors and matrices are denoted by boldfaced lower and uppercase letters, respectively, while scalars are represented by lowercase letters. The transpose, Hermitian, conjugate, and inverse of a matrix $\mathbf{A}$ are denoted by $\mathbf{A}^{T}$, $\mathbf{A}^{H}$, $\mathbf{A}^{*}$, and $\mathbf{A}^{(-1)}$. $\odot$ and $\otimes$ denote the Hadamard (element-wise) and Kronecker products, $\mathrm{vec}(\cdot)$ column-wise vectorization, and $\mathrm{diag}(\mathbf{x})$ the diagonal matrix with $\mathbf{x}$ on its diagonal. $A_{i,j}$ is the $(i,j)$th entry of $\mathbf{A}$. Furthermore, $|\mathcal{S}|$ is the cardinality of set $\mathcal{S}$ and $|x|$ the modulus of scalar $x$; $\|\cdot\|_0$ and $\|\cdot\|_2$ are the $\ell_0$ pseudo-norm and the $\ell_2$ norm. $\mathcal{CN}(0,\sigma^2)$ denotes the circularly complex Gaussian distribution with variance $\sigma^2$.
\section{System Model}
\label{sec:model}
We consider an OFDM-based ISAC system in which a base station (BS) senses $K$ targets. Since the focus of this work is on RS pattern design, spatial processing is assumed to have been performed beforehand, and the corresponding array gains are absorbed into the effective complex radar cross-section (RCS) coefficients. We adopt an equivalent single-input single-output sensing model and estimate the delay, Doppler shift, and complex RCS coefficient of each target.
\subsection{Signal Model}
The BS transmits an OFDM frame comprising $N$ subcarriers and $M$ consecutive OFDM symbols. Let $\mathbf{X} \in\mathbb{C}^{N\times M}$ denote the transmitted-symbol matrix. The pair $(n,m)$ denote the RE located on the $n$th subcarrier and the $m$th OFDM symbol, where $n\in\{0,\ldots,N-1\}$ and $m\in\{0,\ldots,M-1\}$. The complete TF resource grid can be written as 
\begin{equation} 
\mathcal G = \{0,\ldots,N-1\} \times \{0,\ldots,M-1\}. \label{eq:tf_grid} 
\end{equation}
Let $\mathbf{P} \in\{0,1\}^{N\times M}$ represent the binary RS pattern matrix, where $P_{n,m}=1$ if and only if RS is allocated to RE $(n,m)$. The set of REs allocated to RS can be written as
\begin{equation}
\Sset \;=\; \big\{(n,m)\in\Gset :\, P_{n,m}=1\big\},
\qquad |\Sset| = Q,
\label{eq:support}
\end{equation}
where $Q$ denotes the total number of REs allocated for the sensing. The corresponding RS density is $\theta=Q/(NM)$, which represents the fraction of the REs allocated to sensing. The sensing symbol matrix $\mathbf{S}$ can be written as
\begin{equation}
\mathbf{S} \;=\; \mathbf{P}\odot\mathbf{X},
\qquad S_{n,m}=P_{n,m}X_{n,m},
\label{eq:S}
\end{equation}
where $\odot$ denotes the Hadamard product and $S_{n,m}$ represents the QPSK symbol on the $n$th subcarrier and the $m$th OFDM symbol. Thus, $S_{n,m}=X_{n,m}$ for $(n,m)\in\mathcal S$ while $S_{n,m}=0$ on the remaining REs. The transmitted time-domain signal \cite{wang2025sensing} can be written as
\begin{align} 
s(t) = \sum _{n=0}^{N-1} \sum _{m=0}^{M-1} S_{n,m} e^{j2\pi n\Delta_f t} \text {rect}\left ({{\frac {t-mT}{T}}}\right), 
\end{align}
where $\Delta_f$ and $\text {rect}\left ({{\frac {t}{T}}}\right)$ represent the subcarrier spacing and the rectangular pulse, respectively. Furthermore, $T = T_{s} + T_{CP}$ represents the total duration of the OFDM symbol where $T_s$ and $T_{CP}$ denote the OFDM symbol duration and cyclic prefix (CP) duration, respectively. For simplicity, the $k$th target is modeled as a point scatterer located at range $R_k$ with radial velocity $v_k$ \cite{wei2024multiple, khosroshahi2024doppler}. The corresponding round-trip delay $\tau_k$ and Doppler shift $f_{\mathrm D,k}$ can be written as 
\begin{equation} \tau_k=\frac{2R_k}{c}, \qquad f_{\mathrm D,k} = \frac{2v_k}{\lambda_{\mathrm c}} = \frac{2v_kf_{\mathrm c}}{c}, \label{eq:target_parameters} 
\end{equation} 
where $c$ denotes the speed of light, $f_{c}$ is the carrier frequency, and $\lambda_{c}=c/f_{c}$ is the carrier wavelength. Following demodulation and removal of the CP \cite{sturm2011waveform}, the sensing signal $Y_{n,m}$ received on RE $(n,m)$ can be expressed as
\begin{equation}
Y_{n,m} = S_{n,m}\sum_{k=1}^{K} g_k\, e^{-\jmath 2\pi n \Delta_f\, \tau_k}\, e^{\jmath 2\pi m T\, f_{D,k}} + W_{n,m},
\label{eq:rx}
\end{equation}
where $g_k$ represents the RCS coefficient of the $k$th target and $W_{n,m}\sim\mathcal{CN}(0,\sigma^2)$ denotes the additive white complex Gaussian noise (AWGN) with variance $\sigma^2$.
\subsection{Sparse Delay-Doppler Representation}
\label{ssec:sparse}
For target parameter estimation, the sensing scene environment is discretized into $N_\tau$ delay and $N_\nu$ Doppler bins \cite{sen2010sparsity}. For simplicity, we consider an on-grid target representation and assume that DD grids are uniformly spaced, i.e., $\tau_u   = \frac{u}{N_\tau \,\Delta_f}, \quad u = 0,1,\ldots,N_\tau-1$ and $\nu_v  = \frac{v}{N_\nu \,T},    \quad v = 0,1,\ldots,N_\nu-1$.  The proposed pattern design depends only on the RS support $\mathcal{S}$ and the DD grid, not on the target parameters. Therefore, the received symbol in \eqref{eq:rx} can be rewritten as
\begin{align}\label{SparseRxSignal}
    Y_{n,m} = S_{n,m} \sum_{u=0}^{N_\tau-1}
\sum_{v=0}^{N_\nu-1} g_{u,v} e^{-j2\pi n \Delta_f \tau_u}
e^{j2\pi m T \nu_v} + W_{n,m},
\end{align}
where $g_{u,v}$ represents the complex RCS coefficient of the target present in the $u$th delay and $v$th Doppler bin. If no target is present in the $(v,u)$th bin, then $g_{u,v}= 0$. Define the delay steering matrix $\mathbf{F}_{\tau}\in\mathbb{C}^{N\times N_\tau}$ and the Doppler steering matrix
$\mathbf{F}_{\nu}\in\mathbb{C}^{M\times N_\nu}$ as
\begin{equation*}\label{eq:Phi_full}
  \mathbf{F}_{\tau} \;=\;
  \begin{bmatrix}
    e^{-j2\pi(0)\Delta_f\tau_0}  & \cdots & e^{-j2\pi(0)\Delta_f\tau_{N_\tau-1}} \\[4pt]
    e^{-j2\pi(1)\Delta_f\tau_0}
      & \cdots & e^{-j2\pi(1)\Delta_f\tau_{N_\tau-1}} \\[4pt]
    \vdots & \ddots & \vdots \\[4pt]
    e^{-j2\pi(N-1)\Delta_f\tau_0}
      & \cdots & e^{-j2\pi(N-1)\Delta_f\tau_{N_\tau-1}}
  \end{bmatrix},
\end{equation*}
\begin{equation*}\label{eq:Psi_full}
  \mathbf{F}_{\nu}
  \;=\;
  \begin{bmatrix}
    e^{j2\pi(0)T\nu_0} 
      & \cdots & e^{j2\pi(0)T\nu_{N_\nu-1}} \\[4pt]
    e^{j2\pi(1)T\nu_0}  & \cdots & e^{j2\pi(1)T\nu_{N_\nu-1}} \\[4pt]
    \vdots & \ddots & \vdots \\[4pt]
    e^{j2\pi(M-1)T\nu_0}
      & \cdots & e^{j2\pi(M-1)T\nu_{N_\nu-1}}
  \end{bmatrix},
\end{equation*}
where $[\mathbf{F}_{\tau}]_{n,u} = e^{-\jmath 2\pi n \Delta_f \tau_u}
= e^{-\jmath 2\pi n u / N_\tau}$ and $[\mathbf{F}_{\nu}]_{m,v} = e^{\jmath 2\pi m T \nu_v}
= e^{\jmath 2\pi m v/N_\nu}$. Let matrix $\mathbf{G}\in\mathbb{C}^{N_\tau\times N_\nu}$ collect the RCS coefficients over the DD grid. Under the sparse-scene assumption, at most $K$ entries of $\mathbf{G}$ are non-zero, i.e., $\|\mathbf{G}\|_0 = K \ll N_\tau N_\nu $. Therefore, using $\mathbf{S} = \mathbf{P}\odot\mathbf{X}$, the received signal
matrix $\mathbf{Y}\in\mathbb{C}^{N\times M}$ can be written as
\begin{equation}\label{eq:matrix}
  \mathbf{Y}
  = \bigl(\mathbf{P}\odot\mathbf{X}\bigr)\odot
    \bigl(\mathbf{F}_{\tau}\,\mathbf{G}\,\mathbf{F}_{\nu}^T\bigr) + \mathbf{W},
\end{equation}
where the double sum in \eqref{SparseRxSignal} at $(n,m)$ equals the
$(n,m)$th entry of the product $\mathbf{F}_{\tau} \mathbf{G}\mathbf{F}_{\nu}^T$ i.e., $\bigl[\mathbf{F}_{\tau} \mathbf{G}\mathbf{F}_{\nu}^T\bigr]_{n,m} = \sum_{u,v} g_{u,v}\, e^{-j2\pi n\Delta_f\tau_u}\, e^{j2\pi mT \nu_v}$ and $\mathbf{W}\in\mathbb{C}^{N\times M}$ denotes the AWGN matrix. Next, we vectorize the received signal model by utilizing two computational rules. For any two matrices $\mathbf{A}, \mathbf{B} \in \mathbb{C}^{N\times M}$, vectorizing their element-wise product gives
\begin{equation}\label{eq:hadamard_vec}
  \vvec(\mathbf{A}\odot\mathbf{B})
  = \diag\!\bigl(\vvec(\mathbf{A})\bigr)\;\vvec(\mathbf{B}).
\end{equation}
For matrices $\mathbf{A}$, $\mathbf{B}$, $\mathbf{C}$, it holds that
\begin{equation}\label{eq:vec_identity}
  \vvec(\mathbf{A}\mathbf{B}\mathbf{C})
  = \bigl(\mathbf{C}^T\otimes\mathbf{A}\bigr)\,\vvec(\mathbf{B}).
\end{equation}
By applying above identities to $\mathbf{F}_{\tau}\mathbf{G}\mathbf{F}_{\nu}^T$ with
$\mathbf{A}=\mathbf{F}_{\tau}$, $\mathbf{B}=\mathbf{G}$, $\mathbf{C}=\mathbf{F}_{\nu}$, we obtain
\begin{align}\label{eq:vec_channel}
  \vvec\!\bigl(\mathbf{F}_{\tau}\mathbf{G}\mathbf{F}_{\nu}^T\bigr)
  =& \bigl(\mathbf{F}_{\nu}\otimes\mathbf{F}_{\tau}\bigr)\,\vvec(\mathbf{G}) 
  = \bigl(\mathbf{F}_{\nu}\otimes\mathbf{F}_{\tau}\bigr)\,\mathbf{g},
\end{align}
where $\mathbf{g} = \operatorname{vec}(\mathbf{G}) \in \mathbb{C}^{N_\tau N_\nu \times 1}$ denotes the sparse RCS coefficient vector. Under column-wise vectorization, grid point $(u,v)$ maps to the linear index $\ell(u,v)=u+vN_\tau+1$, i.e., $[\mathbf{g}]_{\ell(u,v)}=g_{u,v}$. Thus, the vectorized sparse recovery signal model can be written as 
\begin{align}\label{Eqseparate}
\mathbf{y} =& \operatorname{diag} \left( \operatorname{vec}(\mathbf{P}\odot\mathbf{X})
\right) \left( \mathbf{F}_{\nu}\otimes\mathbf{F}_{\tau}
\right) \mathbf{g} + \mathbf{w} \nonumber \\
=& \mathbf{A}\mathbf{g} + \mathbf{w},
\end{align}
where $ \mathbf{y} = \operatorname{vec}(\mathbf{Y})$ and $\mathbf{A} \in \mathbb{C}^{NM \times N_\tau N_\nu} $ is the sensing dictionary matrix. The mutual coherence of the sensing matrix $\mathbf{A}$ is a key factor that determines the performance of sparse recovery methods \cite{4472240, 1337101, donoho2003optimally, anitori2012design}, and it is defined as 
\begin{equation}
\mu(\A) \;=\; \max_{(u,v)\neq(u',v')}\; \frac{\big|\mathbf{a}_{(u,v)}^{\mathsf H}\,
\mathbf{a}_{(u',v')}\big|} {\|\mathbf{a}_{(u,v)}\|_2\,\|\mathbf{a}_{(u',v')}\|_2}.
\label{eq:mudef}
\end{equation} 
A regular RS allocation is well suited for communication-channel estimation, wherein the channel coefficients are first estimated at the RS-bearing REs and subsequently interpolated to the data-bearing REs.
The conventional 5G NR RSs, such as DMRS3 \cite{3gpp_ts_38_211_v16_5_0}, are primarily designed for communication reliability. However, due to their periodic RE allocation structure, these RS patterns generate sensing matrices with high mutual coherence, which produce strong ambiguity peaks and high sidelobe levels in the RD map \cite{wei2024multiple, khosroshahi2024doppler, wei20235g}. These effects are not as pronounced in single-target scenarios; however, they significantly degrade performance in multi-target scenarios \cite{wang2025sensing}. 
Thus, we propose an RS pattern design framework by minimizing the mutual coherence of the resulting sensing dictionary. In the next Section, we show that this criterion is equivalent to minimizing the largest normalized nonzero coefficient of the 2D RS pattern spectrum. Thus, the resulting RS pattern reduces periodicity in RE allocation and increases the incoherence of the sensing matrix.
\section{Sensing-Driven RS Pattern Design and Sparse Parameter Estimation}
\label{sec:framework}
In this section, we introduce the proposed RS pattern-design framework. We first show that, under uniform DD grids and constant-modulus RS symbols, the mutual coherence of the sensing dictionary is determined by the maximum nonzero-offset magnitude of the 2D spectrum of the RS pattern matrix. This result motivates the peak-sidelobe minimization of the binary RS pattern spectrum as the sensing metric. Furthermore, maximum RS-spacing constraints are introduced to maintain adequate RS density across the TF grid. Subsequently, a feasible RS initialization is constructed using a maximum RS-spacing set followed by a minimum-redundancy augmentation. Finally, the resulting binary pattern-design problem is solved using an SA algorithm.
\subsection{Mutual Coherence and the Pattern Spectrum}
\label{ssec:coherence}
The sparse-recovery performance is limited by the correlation between distinct columns of the sensing dictionary matrix. Direct evaluation of mutual coherence requires the construction of the complete Gram matrix of the sensing dictionary. However, the Fourier structure of $\mathbf{A}$ allows all pairwise correlations to be expressed directly in terms of the binary RS pattern. To establish a correspondence between the pairwise correlations of the sensing dictionary and the 2D DFT of the RS pattern, we consider a DFT-aligned DD grid such that $N_\tau=N$ and $N_\nu=M$. The 2D pattern spectrum of a binary matrix $\mathbf{P}$ is defined as
\begin{align}
\lambda_{\mathbf P}(p,q) \;=\;
\sum_{n=0} \sum_{m=0} P_{n,m}
e^{-\jmath 2\pi n p/N}\, e^{\jmath 2\pi m q/M}.
\label{eq:chii}
\end{align}
\begin{lemma}[Properties of the pattern spectrum] 
The pattern spectrum $\lambda_{\mathbf P}(p,q)$ is periodic with periods $N$ and $M$. Furthermore it satisfies 
\begin{equation} 
\lambda_{\mathbf P}(-p,-q) = \lambda_{\mathbf P}^{*}(p,q), \qquad \lambda_{\mathbf P}(0,0)=Q. \label{eq:pattern_properties} 
\end{equation} 
\end{lemma} 
\begin{proof} Since $P_{n,m}=1$ for $(n,m)\in\Sset$ and zero otherwise, 
\begin{equation} \lambda_{\mathbf P}(p,q) = \sum_{(n,m)\in\Sset} e^{-\jmath 2\pi np/N} e^{\jmath 2\pi mq/M}, \qquad (p,q)\in\mathbb Z^2. \label{eq:chi} 
\end{equation} 
The integer-valued indices $n$ and $m$ imply periodicity with periods $N$ and $M$, respectively. Since $\mathbf{P}$ is real-valued, it also satisfies the Hermitian-symmetry property, i.e. $\lambda_{\mathbf P}(-p,-q) = \lambda_{\mathbf P}^{*}(p,q)$. At the zero-offset $(p,q) = (0,0)$ every exponential term in \eqref{eq:chi} equals unity. Consequently, the contributions of all $Q$ REs add constructively, yielding $\lambda_{\mathbf P}(0,0) = Q$. 
\end{proof}

\begin{proposition}[Coherence equals normalized peak sidelobe]
\label{prop:psl}
Under the assumption of uniform DD grids, every sensing-dictionary column has equal energy $\|\mathbf{a}_{(u,v)}\|_2^2 = Q$ $\forall(u,v)$, and the inner product between the columns corresponding to DD grid points $(u,v)$ and $(u',v')$ satisfies
\begin{equation}
\mathbf{a}_{(u,v)}^{\mathsf H}\,\mathbf{a}_{(u',v')}
\;=\; \lambda_{\mathbf P}(u'-u,\; v'-v).
\label{eq:gram}
\end{equation}
Consequently,
\begin{equation}
\mu(\A) \;=\;
\frac{1}{Q}\,
\max_{(p,q)\in\Omega\setminus\{(0,0)\}}
\big|\lambda_{\mathbf P}(p,q)\big|,
\label{eq:mupsl}
\end{equation}
where
$\Omega=\{-(N_\tau-1),\dots,N_\tau-1\}\times
\{-(N_\nu-1),\dots,N_\nu-1\}$ is the set of realizable grid offsets. Note that \eqref{eq:mupsl} is not an intrinsic property of mutual coherence but a consequence of the shift-invariant structure of the sensing dictionary matrix.
\end{proposition}
\begin{proof}
From \eqref{Eqseparate}$, \mathbf a_{(u,v)}$ is the column of $\mathbf A = \mathrm{diag}(\mathrm{vec}(\mathbf P\odot\mathbf X))(\mathbf F_M\otimes\mathbf F_N)$ associated with grid point $(u,v)$. Since $[\mathbf F_N]_{n,u}=e^{-\jmath2\pi nu/N}$ and $[\mathbf F_M]_{m,v}=e^{\jmath2\pi mv/M}$, $\mathrm{diag}(\mathrm{vec}(\mathbf P\odot\mathbf X))$ scales row $(n,m)$ by $P_{n,m}X_{n,m}$. The $(n,m)$th entry of column $\mathbf a_{(u,v)}$ at RE $(n,m)$ is given as
\begin{equation}
[\mathbf a_{(u,v)}]_{n,m} = P_{n,m}X_{n,m}\,
e^{-\jmath2\pi nu/N}\,e^{\jmath2\pi mv/M}.
\end{equation}
Both complex exponentials have unit modulus, so
$|[\mathbf a_{(u,v)}]_{n,m}| = |P_{n,m}X_{n,m}|$. Since, $|X_{n,m}|=1$ on $\mathcal S$, hence $|P_{n,m}X_{n,m}|=1$ for
$(n,m)\in\mathcal S$ and $0$ otherwise. Thus, summing over the grid yields
\begin{equation}
\|\mathbf a_{(u,v)}\|_2^2 = \sum_{(n,m)}|P_{n,m}X_{n,m}|^2 = |\mathcal S| = Q,
\end{equation}
for every $(u,v)$, the column energy depends only on the RS support, not on which DD point it represents. Furthermore,
\begin{align}
\mathbf a_{(u,v)}^H\mathbf a_{(u',v')} =& \sum_{(n,m)}\;
P_{n,m}X_{n,m}^{*}\,P_{n,m}X_{n,m} e^{\jmath2\pi nu/N}\nonumber \\ & \times e^{-\jmath2\pi nu'/N} e^{-\jmath2\pi mv/M}e^{\jmath2\pi mv'/M}
\end{align}
since $P_{n,m}\in\{0,1\}$, we have
$P_{n,m}^2=P_{n,m}$ and $|X_{n,m}|^2=1$ on $\mathcal S$, so we get
\begin{align}
\mathbf{a}_{(u,v)}^{\mathsf H}\mathbf{a}_{(u',v')}
&=
\sum_{(n,m)\in\mathcal{S}}
e^{-\jmath 2\pi n(u'-u)/N}
e^{\jmath 2\pi m(v'-v)/M}
\nonumber\\
&=
\lambda_{\mathbf{P}}(u'-u,v'-v),
\label{eq:gram_proof}
\end{align}
which proves \eqref{eq:gram}. 

Note that Proposition \ref{prop:psl} characterizes the sensing dictionary on the DFT-aligned DD grid. For off-grid targets, the sensing dictionary exhibits basis mismatch. The optimized RS pattern can also be employed in this case, since its design does not require knowledge of the true target delays and Doppler shifts because it depends only on $\mathcal{S}$.
Finally, since every dictionary column has norm $\sqrt{Q}$, substituting \eqref{eq:gram_proof} into the definition of mutual
coherence yields
\begin{align}
\mu(\mathbf{A}) &= \max_{(u,v)\neq(u',v')} \frac{ \left| \mathbf{a}_{(u,v)}^{\mathsf H} \mathbf{a}_{(u',v')} \right| }{ \left\|\mathbf{a}_{(u,v)}\right\|_{2} \left\|\mathbf{a}_{(u',v')}\right\|_{2} } \nonumber\\ &= \frac{1}{Q} \max_{(p,q)\in\Omega\setminus\{(0,0)\}} \left|\lambda_{\mathbf{P}}(p,q)\right|,
\end{align}
where $(p,q)=(u'-u,v'-v)$. This proves \eqref{eq:mupsl}.
\end{proof}

Proposition~\ref{prop:psl} states that the Gram matrix of the sensing dictionary depends only on the grid offsets $(p,q)=(u'-u,\,v'-v)$. Thus $|\lambda_{\mathbf P}(p,q)|/Q$ represents the discrete point-spread (ambiguity) function of the RS pattern, and the mutual coherence is exactly its peak sidelobe level. Thus, the pattern design problem reduces to spectral shaping of a binary 2-D sequence, which leads to the following consequences.
\begin{corollary}[Sidelobe-energy invariance]
\label{cor:isl}
By Parseval's theorem,
$\sum_{p=0}^{N-1}\sum_{q=0}^{M-1}|\lambda_{\mathbf P}(p,q)|^2 = NMQ$.
Hence, the integrated sidelobe energy
\begin{equation}
\sum_{(p,q)\neq(0,0)}\big|\lambda_{\mathbf P}(p,q)\big|^2
\;=\; Q\,(NM-Q)
\label{eq:isl}
\end{equation}
is identical for every pattern with $Q$ active REs. 
\end{corollary}
This corollary demonstrates that pattern design can only redistribute sidelobe energy. This motivates a peak-sidelobe objective rather than a total-energy objective.
\begin{remark}[]
\label{rem:dmrs}
A comb-type allocation with frequency spacing $d_f$ and symbol spacing $d_t$, e.g., DMRS3, results in grating lobes of full height $|\lambda_{\mathbf P}|\approx Q$ at all offsets $(p,q)\in(N/d_f)\mathbb{Z}\times(M/d_t)\mathbb{Z}$, so that $\mu(\A)\approx 1$. These grating lobes are precisely the DD ambiguities observed in the RD maps as shown in the simulation results section. An aperiodic pattern spreads the same total sidelobe energy \eqref{eq:isl} quasi-uniformly, producing lower and more uniformly distributed sidelobes. Thus, minimizing \eqref{eq:mupsl} is equivalent to reducing the largest nonzero-offset spectral coefficient.
\end{remark}
Note that the zero offset $(p,q)=(0,0)$ corresponds to the main peak of the pattern spectrum. All nonzero offsets represent correlations between distinct DD grid points and contribute directly to the ambiguity and sparse-recovery performance. Hence, only the zero-offset term is excluded when evaluating the peak sidelobe. We define $\mathcal E_{\rm nat}=\{(0,0)\}$, and the maximum normalized sidelobe is evaluated as
\begin{equation}
\mu_{\mathcal E}(\mathcal S) = \frac{1}{Q} \max_{(p,q)\in\Omega\setminus\mathcal E_{\rm nat}} \left|\lambda_{\mathbf P}(p,q)\right|.
\label{eq:muE}
\end{equation}
From Proposition~\ref{prop:psl}, this quantity is exactly the mutual coherence of the sensing dictionary, i.e., $\mu_{\mathcal E}(\mathcal S)=\mu(\mathbf A)$. Hence, minimizing \eqref{eq:muE} suppresses the largest correlation between any two distinct DD grids, or equivalently, the strongest nonzero ambiguity sidelobe of the RS pattern.
\subsection{Maximum RS-spacing Constraints} \label{subsec:coverage_constraints}
The coherence criterion in \eqref{eq:muE}
characterizes the sensing quality of an RS pattern. However, minimizing the pattern-spectrum sidelobes without additional constraints may produce highly clustered RS allocations with large pilot-free intervals. Such patterns are unsuitable for communication-channel estimation because reliable interpolation requires sufficiently dense sampling along TF dimensions. This section introduces RS-spacing constraints to retain a minimum TF sampling density that upper-bounds the maximum time and frequency domain sampling intervals. Let $n^{(1)}<\dots<n^{(N')}$ denote the distinct occupied subcarrier indices of $\Sset$ and $m^{(1)}<\dots<m^{(M')}$ the distinct occupied symbol indices, where $N'$ and $M'$ denote the numbers of distinct occupied subcarriers and OFDM symbols, respectively. Furthermore, to also account for unsampled margins at edges, the auxiliary boundary indices are defined as
\begin{align}\label{VirtualidxCons}
n^{(0)} = -1, n^{(N'+1)}=N, \nonumber \\
m^{(0)}=-1, m^{(M'+1)}=M.
\end{align}
Note that these indices do not correspond to physical REs. They are
introduced to express the interior and boundary gaps. The corresponding frequency and time domain gap sequences are defined as
\begin{equation}
\Delta_n^{(\ell)} = n^{(\ell+1)}-n^{(\ell)},
\qquad
\Delta_m^{(k)} = m^{(k+1)}-m^{(k)}.
\label{eq:gaps}
\end{equation}
Thus, the maximum RS-spacing constraints can be written as
\begin{equation}
\max_{\ell}\Delta_n^{(\ell)} \leq b_2, \qquad \max_{k}\Delta_m^{(k)} \leq b_1,
\label{eq:bounded_gap_constraints}
\end{equation}
where $b_2$ and $b_1$ denote the maximum allowable spacings along the frequency and time dimensions, respectively. Hence, no run of consecutive $b_2$ subcarriers and consecutive $b_1$ OFDM symbols is left entirely without an RS. Unlike interior-only spacing conditions, \eqref{eq:bounded_gap_constraints} also controls the unsampled margins at the boundaries. An important property of \eqref{eq:bounded_gap_constraints} is monotonicity. If
$\Sset_1\subseteq\Sset_2$ and $\Sset_1$ satisfies \eqref{eq:bounded_gap_constraints}, then $\Sset_2$ also satisfies \eqref{eq:bounded_gap_constraints}, because adding an RE can only preserve or reduce the existing time- and frequency-domain gaps. This property is exploited in the feasible initialization developed next. The bounds $b_2$ and $b_1$ are selected according to the delay and Doppler spreads of the communication channel. For regular TF sampling, conventional DD sampling conditions motivate the following choices of the TF-domain spacing bounds \cite{fertl2010channel}
\begin{equation}
b_2\,\Delta_f \le \frac{1}{\tau^{\mathrm{ch}}_{\max}},
\qquad
b_1\, T \le \frac{1}{2\,\nu^{\mathrm{ch}}_{\max}},
\label{eq:b1b2}
\end{equation}
where $\tau^{\mathrm{ch}}_{\max}$ and $\nu^{\mathrm{ch}}_{\max}$ denote the maximum communication-channel delay and Doppler spreads, respectively. Under a uniformly spaced sampling, the corresponding unambiguous range and velocity can be given as
\begin{equation}
R_{\mathrm{amb}} = \frac{c}{2b_2\Delta_f},
\qquad
|v|
<
v_{\mathrm{amb}} = \frac{\lambda_{\mathrm c}}{4b_1T}.
\label{eq:nominal_ambiguity_span}
\end{equation}
For an general irregular RS pattern, \eqref{eq:bounded_gap_constraints} limits the gaps between occupied subcarriers and OFDM symbols, while the sensing ambiguity is characterized by the complete pattern spectrum $\lambda_{\mathbf P}(p,q)$.

The sensing objective derived in Section \ref{ssec:coherence} and the maximum RS-spacing conditions introduced in Section \ref{subsec:coverage_constraints} can now be combined into a single RS pattern-design problem. Specifically, the objective is to select $Q$ REs from the TF grid such that the maximum normalized nonzero-offset coefficient of the RS-pattern spectrum is minimized, while satisfying the maximum frequency and time domain spacing constraints. Accordingly, the original design problem is formulated as
\begin{align}\label{InitialOptProblem}
\underset{\mathcal S\subseteq\mathcal G}{\operatorname{minimize}}
\quad & \mu_{\mathcal E}(\mathcal S) \nonumber \\
 \operatorname{subject\ to} \quad & |\mathcal S|=Q, \nonumber \\
& \max_{\ell}\Delta_n^{(\ell)}\leq b_2, \nonumber \\
& \max_{k}\Delta_m^{(k)}\leq b_1.
\end{align}
Problem \eqref{InitialOptProblem} is a binary combinatorial subset-selection problem. An exhaustive search requires computation of $\binom{NM}{Q}$ RS supports. For example, for $N = 84$, $M = 56$ and $Q = 672$, the unconstrained search space contains approximately $10^{836}$ possible supports, which is infeasible even when the RS pattern is optimized offline. Thus, it is computationally expensive for practical OFDM ISAC systems. Furthermore, it is important to note that a randomly generated initial pattern violates the RS-spacing constraints or provides an unsuitable starting point for the subsequent local optimization. To address these issues, we next construct a feasible initial RS support.
\subsection{Two-Stage RS Pattern Initialization}
\label{ssec:init}
We construct the initial support in two stages. First, a small RS-spacing set is generated to ensure feasibility. The remaining RS elements are then added using a greedy minimum-redundancy criterion to obtain a more favorable initial pattern.
%First, a sparse bounded-gap set guarantees the bounded-gap constraints. The remaining REs are then added using a difference-balanced rule motivated by the minimum-redundancy principle.
\subsubsection{Initial RS-spacing Set}
We first construct a small set $\Bset$ satisfying \eqref{eq:bounded_gap_constraints}
by construction. Define the auxiliary boundary indices sets as $\mathcal F=\{0,\, b_2,\, 2b_2,\dots, b_2\lfloor(N-1)/b_2\rfloor\}$ and $\mathcal T=\{0,\, b_1,\, 2b_1,\dots, b_1\lfloor(M-1)/b_1\rfloor\}$. Together with the auxiliary boundary indices in \eqref{VirtualidxCons}, the sets $\mathcal F$ and $\mathcal T$ ensure that all frequency and time domain gaps are bounded by $b_2$ and $b_1$, respectively. The initial RS-spacing set is defined as
\begin{equation}
\Bset =
\big\{(f_i,\psi_i): f_i\in\mathcal F\big\}
\cup
\big\{(\phi_j,t_j): t_j\in\mathcal T\big\},
\label{eq:backbone}
\end{equation}
where the paired coordinates $\psi_i\in\{0,\dots,M-1\}$ and
$\phi_j\in\{0,\dots,N-1\}$ are selected irregularly to avoid a periodic structure. Repeated REs in the union are retained only once.
The size of the RS-spacing set is bounded as $|\Bset|\le\lceil N/b_2\rceil+\lceil M/b_1\rceil\ll Q$. By monotonicity, every superset of $\Bset$ is feasible; thus, no explicit gap checks or repair operations are required during the subsequent search. To reduce the restriction imposed by a particular RS-spacing set realization, the irregular paired coordinates in \eqref{eq:backbone} are regenerated across independent restarts.
\subsubsection{Minimum-Redundancy Augmentation}
Although the maximum RS-spacing set guarantees TF gap bounds, it does not necessarily yield low mutual coherence. The remaining $Q - |\Bset|$ REs are added using a minimum-redundancy principle that distributes the pairwise TF differences as evenly as possible.
For two active REs $\mathbf s=(n,m), \mathbf s'=(n',m')$, their cyclic TF difference is defined as
\begin{equation}
\mathbf s\ominus\mathbf s' = \left((n-n')\bmod N,\, (m-m')\bmod M \right).
\label{eq:cyclic_difference}
\end{equation}
For an offset $d=(d_1,d_2)\in\mathbb Z_N\times\mathbb Z_M$, the cyclic pattern autocorrelation is defined as
\begin{equation}
r_{\mathcal S}(d) = \left| \left\{ (\mathbf s,\mathbf s') \in\mathcal S\times\mathcal S: \mathbf s\ominus\mathbf s'=d \right\} \right|.
\label{eq:difference_multiplicity}
\end{equation}
Thus, $r_{\mathcal S}(d)$ counts the number of ordered RS pairs having the same cyclic TF separation $d$.
The cyclic autocorrelation and the pattern spectrum are related through the 2D Wiener–Khinchin identity. In particular,
\begin{align}\label{WK_Identity}
|\lambda_{\mathbf P}(p,q)|^2 =\sum_{d} r_{\Sset}(d)\, e^{-\jmath2\pi(d_1 p/N - d_2 q/M)}.
\end{align}
This equation shows that the power spectrum of the RS pattern is the 2D DFT of its cyclic difference-multiplicity function. Repeated occurrence of a small number of differences may create large spectral peaks, whereas a more uniform difference distribution produces a flatter spectrum. 
Motivated by the minimum-redundancy principle in direction-of-arrival estimation \cite{Moffet1968}, we greedily add the remaining REs. Starting from $\mathcal S\leftarrow\mathcal B$, consider an inactive RE $c\in\mathcal G\setminus\mathcal S$. The effectiveness of adding $c$ is first measured by
\begin{equation}
J_1(c) = \max_{d \neq 0} r_{\mathcal S\cup\{c\}}(d),
\label{eq:max_difference_multiplicity}
\end{equation}
which represents the largest multiplicity of any nonzero
cyclic difference after adding $c$. A secondary metric is
\begin{equation}
J_2(c) = \sum_{d \neq 0} r_{\mathcal S\cup\{c\}}^2(d),
\label{eq:difference_concentration}
\end{equation}
which penalizes an uneven distribution of the cyclic-difference multiplicities. A larger value indicates that the differences are concentrated at a small number of offsets, whereas a smaller value corresponds to a more uniform difference distribution. The next RE is selected as
\begin{equation}
c^\star = \underset{c\in\mathcal G \setminus \mathcal{S}}{\operatorname{arg\,min}}
\left(J_1(c),J_2(c)
\right).
\label{eq:difference_augmentation}
\end{equation}
Note that $J_1(c)$ is minimized first, while $J_2(c)$ is used only to break ties. Therefore, the selected RE prevents any single TF separation from being repeated excessively and, among REs with the same worst repetition count, selects the one for which the remaining pairwise differences are distributed more uniformly. 
In this way, the augmentation limits both the largest individual difference multiplicity and the overall unevenness of the difference distribution.

After selecting $c^\star$, it is added to $\mathcal S$, and the difference multiplicities are updated. Since the addition of one RE introduces two ordered differences for each existing RE, namely $c^\star\ominus s$ and $s\ominus c^\star$ for every $s\in\mathcal S$. Hence, the difference multiplicities can be updated incrementally using \(2|\mathcal S|\) updates per RE. The procedure is repeated until \(|\mathcal S|=Q\), yielding the feasible initial support $\mathcal S_{\mathrm{init}}$. The difference-based criterion is used only for initialization and the actual sidelobe objective is minimized in the subsequent refinement stage. 
\subsection{Problem Formulation and Optimization Algorithm}
\label{ssec:opt}
The initial support $\mathcal S_{\mathrm{init}}$ satisfies the cardinality and maximum RS-spacing constraints of \eqref{InitialOptProblem}. During the subsequent refinement, the elements of the initial RS-spacing set $\mathcal B$ are retained, while the remaining active REs are allowed to exchange. Note that the set $\mathcal B$ satisfies the maximum  RS-spacing constraints and adding further REs cannot increase the existing frequency or time-domain gaps. Thus, every support containing $\mathcal B$ remains feasible. For a fixed realization of $\mathcal B$, the proposed RS pattern design problem is formulated as
\begin{equation}
\min_{\Sset\subseteq\Gset}\;
\mu_{\Eset}(\Sset)
\qquad
\text{s.t.}\quad
|\Sset| = Q,
\quad
\Bset \subseteq \Sset,
\label{eq:problem}
\end{equation}
where the maximum  RS-spacing constraint enforces \eqref{eq:bounded_gap_constraints} by monotonicity. Hence, every feasible point of \eqref{eq:problem} satisfies the required RS-spacing without explicitly evaluating the gap sequences. Note that the optimization problem \eqref{eq:problem} is a binary combinatorial subset-selection problem. An exhaustive search would require evaluating $\binom{NM-|\mathcal B|}{Q-|\mathcal B|}$ possible supports and is computationally expensive. To address this issue, a SA-based \cite{482017, 17235, 7513397} RS-spacing constrained pattern design framework is proposed that exchanges one active RE with one inactive RE while preserving the number of active RS elements. Let $\boldsymbol\lambda = \left\{ \lambda_{\mathbf P}(p,q): (p,q)\in\Omega \right\}$. The phasor contributed by an RE $s=(n,m)$ is defined as
\begin{equation}
\phi_s(p,q) = e^{-\jmath2\pi np/N} e^{\jmath2\pi mq/M}, \qquad
(p,q)\in\Omega.
\label{eq:re_phasor_surface}
\end{equation}
Consider an RE exchange that removes $s_{\mathrm{out}} \in \mathcal S\setminus\mathcal B$ and inserts $s_{\mathrm{in}} \in \mathcal G\setminus\mathcal S$, where $s_{\mathrm{out}}$ denotes an active RS location selected for removal from the current support and $s_{\mathrm{in}}$ represents an inactive RE selected for insertion. The updated support can be written as
\begin{equation}
\mathcal S' = \left( \mathcal S\setminus\{s_{\mathrm{out}}\}
\right) \cup \{s_{\mathrm{in}}\}.
\label{eq:support_swap}
\end{equation}
Instead of again computing a complete 2D DFT, the spectrum can be updated as
\begin{equation}
\lambda_{\mathbf P'}(p,q) = \lambda_{\mathbf P}(p,q) - \phi_{s_{\mathrm{out}}}(p,q) + \phi_{s_{\mathrm{in}}}(p,q).
\label{eq:incremental_spectrum_update}
\end{equation}
Thus, one RE exchange can be evaluated in
\(\mathcal O(|\Omega|)\) operations without constructing the
sensing dictionary.
Let $\Delta\mu = \mu_{\mathcal E}(\mathcal S') - \mu_{\mathcal E}(\mathcal S)$ denote the change in mutual coherence. A RE exchange satisfying $\Delta\mu\leq0$ is always accepted. A non-improving RE exchange is accepted with probability
\begin{equation}
P_s = \exp\left( -\frac{\Delta\mu}{T_0\gamma^{t-1}} \right),
\label{eq:annealing_acceptance}
\end{equation}
where $T_0>0$ and $\gamma\in(0,1)$ denote the initial temperature and cooling factor, respectively. Furthermore, $t$ represents the iteration index. Accepting limited number of non-improving exchange during the initial iterations enables the search to avoid local minima, while the decreasing temperature suppresses the acceptance of objective-increasing exchange as the algorithm converges. A step-by-step procedure describing the SA-based pattern design framework is presented in Algorithm~\ref{alg:design}.
% Next Algorithm
\begin{algorithm}[t]
\caption{Maximum RS-spacing-Constrained RS Pattern Design}
\label{alg:design}
\begin{algorithmic}[1]
\Statex \textbf{Input:} $(N,M)$, $\theta$, $(b_1,b_2)$, $\Eset$,
$I_{\max}$, $R$, $T_0$, and $\gamma\in(0,1)$
\State $Q\gets\lfloor\theta NM\rfloor$;
$\mu^\star\gets\infty$; $\Sset^\star\gets\emptyset$
\For{$r=1,\ldots,R$}
    \State Construct $\Bset$ using \eqref{eq:backbone}; obtain
    $\Sset$ by augmentation via \eqref{eq:difference_augmentation}
    until $|\Sset|=Q$
    \State $\bm\lambda\gets\operatorname{FFT2}(\mathbf P(\Sset))$;
    $\mu\gets\mu_{\Eset}(\Sset)$; update
    $(\mu^\star,\Sset^\star)$ if $\mu<\mu^\star$
    \For{$t=1,\ldots,I_{\max}$}
        \State Select $s_{\mathrm{out}}\in\Sset\setminus\Bset$ and
        $s_{\mathrm{in}}\in\Gset\setminus\Sset$
        \State $\lambda' \gets \lambda-\bm\varphi_{s_{\mathrm{out}}}
        +\bm\varphi_{s_{\mathrm{in}}}$
        \State $\mu'\gets\frac{1}{Q}
        \max_{(p,q)\in\Omega\setminus\Eset}|\lambda'(p,q)|$;
        $\Delta\mu\gets\mu'-\mu$
        \If{$\Delta\mu\leq0$ \textbf{or}
        $\operatorname{rand}()<\exp\!\left(
        -\Delta\mu/(T_0\gamma^{t-1})\right)$}
            \State $\Sset\gets
            (\Sset\setminus\{s_{\mathrm{out}}\})
            \cup\{s_{\mathrm{in}}\}$;
            $\lambda \gets \lambda'$; $\mu\gets\mu'$
            \State Update $(\mu^\star,\Sset^\star)$ if
            $\mu<\mu^\star$
        \EndIf
    \EndFor
\EndFor
\State $P^\star_{n,m}\gets 1$ for $\{(n,m)\in\Sset^\star\}$
\State \Return $\mathbf P^\star,\Sset^\star$
\end{algorithmic}
\end{algorithm}
\subsection{Sparse Bayesian Learning (SBL)-Based Sparse Target Estimation} \label{subsec:sbl}
Once the RS pattern $\mathbf P$ matrix is obtained, the corresponding sensing dictionary matrix $\mathbf A$ in \eqref{Eqseparate} is employed for sparse target parameter estimation. Since the number of targets is much less than the number of DD grids, the RCS vector $\mathbf g$ is sparse. We exploit this structure using an SBL framework \cite{wipf2004sparse,10630836}. Once again, the sparse recovery model can be written as
\begin{equation}
    \mathbf y = \mathbf{A} \mathbf{g} +\mathbf{w}.
    \label{eq:sbl_model}
\end{equation}
The SBL-based procedure begins by assigning a parameterized Gaussian prior to $\mathbf g$ as $p(\mathbf {g};\boldsymbol {\Gamma}) = \mathcal {CN}(\mathbf {0};\boldsymbol {\Gamma})$, where
\begin{equation}
\boldsymbol{\Gamma} = \operatorname{diag} \left( \gamma_1,\gamma_2,\ldots,\gamma_{N_\tau N_\nu} \right),
\end{equation}
and $\gamma_i\geq 0$ denotes the hyperparameter associated with the $i$th DD bin. Next, these hyperparameters are estimated through an iterative process using the expectation-maximization (EM) framework.

After convergence, the posterior mean is the sparse estimate of the RCS vector, and it can be recovered as
\begin{equation}
\widehat{\mathbf g} = \boldsymbol{\psi}_g.
\label{eq:sbl_estimate}
\end{equation}
The locations of its dominant coefficients determine the estimated delay and Doppler bins, while their complex amplitudes provide the corresponding effective RCS coefficients. A step-by-step procedure describing the SBL-based RCS coefficient estimation is presented in Algorithm \ref{algosbl_siso}.
 \begin{algorithm}[t!]
 %\scriptsize
\caption{SBL-based Sparse Target Parameter Estimation } \label{algosbl_siso}
\textbf{Input:} Pilot output  $\mathbf{y}$, dictionary matrix $\mathbf{A}$, stopping parameters $\eta \text{\ and\ } S_{\text{max}}$\\
\textbf{Initialization:} $\widehat{\gamma_i}^{(0)}=1, \forall \ i \Rightarrow \widehat{\mathbf\Gamma}^{(0)}=\mathbf{I}_{N_{\tau}N_{\nu}}$,  counter $k = 0$ and  $\widehat{\mathbf{\Gamma}}^{(-1)} = \mathbf{0}_{N_{\tau}N_{\nu} \times N_{\tau}N_{\nu}}$\\
\textbf{while} $\left( \left\Vert \widehat{\boldsymbol{\Gamma}}^{(k)} - \widehat{\boldsymbol{\Gamma}}^{(k-1)} \right\Vert^{2}_{F} \geq \eta\ \  {\text{and} } \ k < S_{\text{max}} \right)$ \textbf{do}
\begin{enumerate}
\item $k = k+1$
\item \textbf{E-step:} Compute the \textit{a posteriori} covariance and mean 
\begin{align*}
\mathbf{\Sigma}^{(k)} &= \bigg[ \sigma^{-2} \mathbf{A}^H  \mathbf{A} + \left( \widehat{\mathbf{\Gamma}}^{(k-1)} \right)^{-1} \bigg]^{-1},\\
\boldsymbol{\psi}^{(k)} &= \sigma^{-2} \mathbf{\Sigma}^{(k)} \mathbf{A}^H \mathbf{y}
\end{align*}
\item \textbf{M-step:} Hyperparameters Update 
\begin{itemize}
    \item[] \textbf{for} $i=1,2,\cdots, N_{\tau}N_{\nu} $; \textbf{do} 
$$\widehat{\gamma}_i^{(k)} = \mathbf{\Sigma}^{(k)}(i,i) + \left\vert \boldsymbol{\psi}^{(k)}(i) \right\vert^2$$
\textbf{end for}
\item[] $\widehat{\mathbf{\Gamma}}^{(k)} = \mathrm{diag}\left( \widehat{\gamma}_1^{(k)}, \widehat{\gamma}_2^{(k)}, \cdots, \widehat{\gamma}_{N_{\tau}N_{\nu}}^{(k)} \right)$
\end{itemize}
\end{enumerate}
\textbf{end while}
\\\textbf{Output:}$\widehat{\mathbf{h}} = \left[  \mathbf{A}^H  \mathbf{A} + \sigma^{2} \left( \widehat{\mathbf{\Gamma}}^{(j)} \right)^{-1} \right]^{-1} \mathbf{A}^H \mathbf{y}$
\end{algorithm}
\begin{figure}
\centering
\subfloat[]{\includegraphics[width=0.5\linewidth]{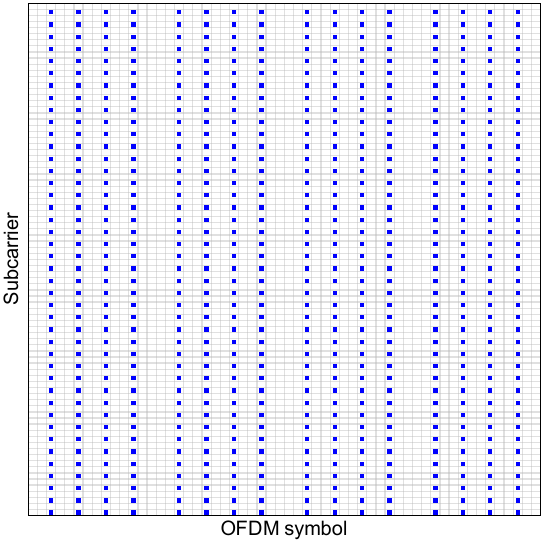}\label{f1a}}
\subfloat[]{\includegraphics[width=0.5\linewidth]{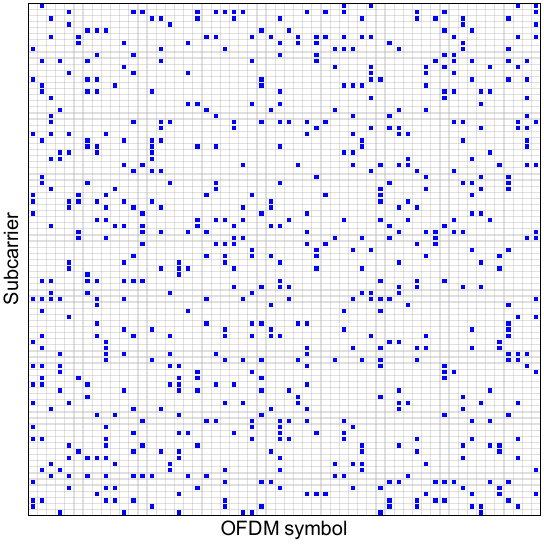}\label{f1b}}
\caption{RS Pattern: a) DMRS3; b) Optimized }\label{fig:pattern}
\end{figure}
\section{Simulation Results}
\label{sec:simulation_results}
\begin{figure*}
\centering
\subfloat[]{\includegraphics[width=0.31\linewidth]{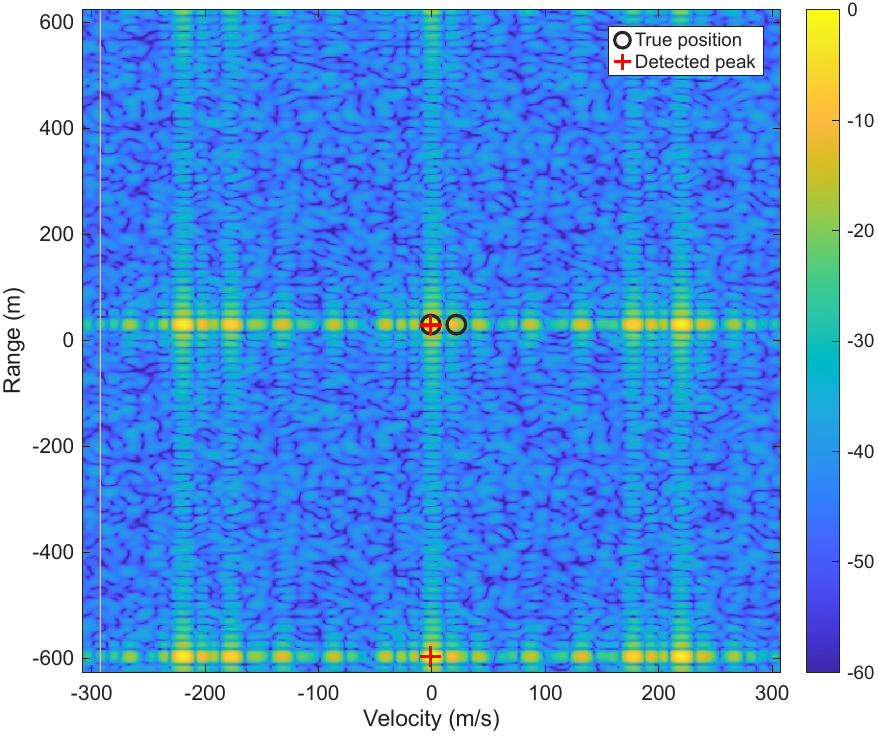}\label{f2a}}
\subfloat[]{\includegraphics[width=0.33\linewidth]{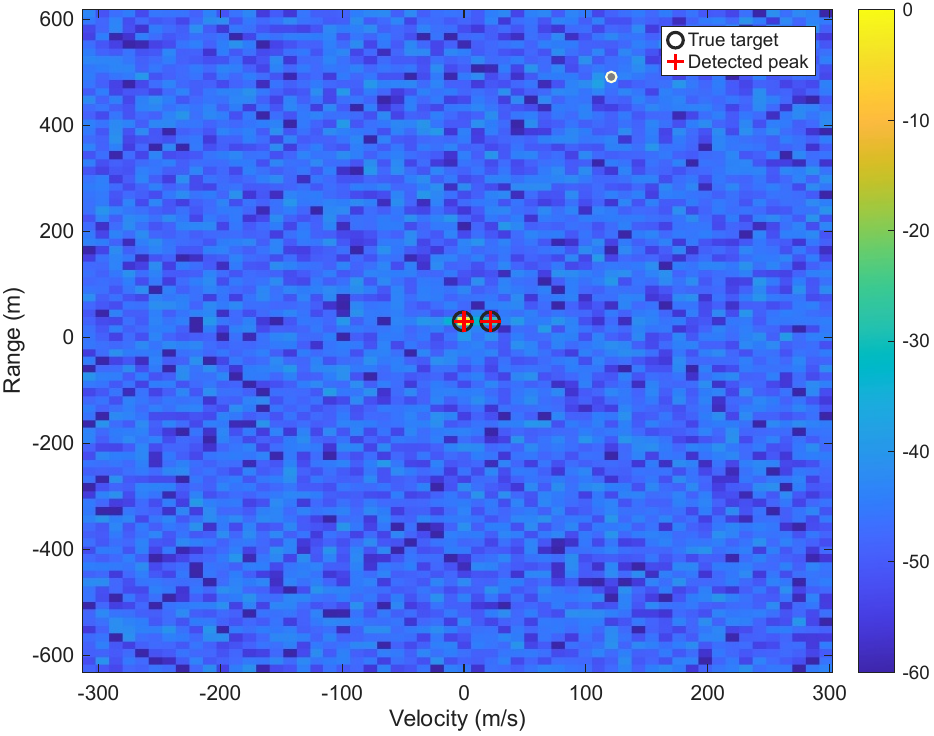}\label{f2b}}
\subfloat[]{\includegraphics[width=0.31\linewidth]{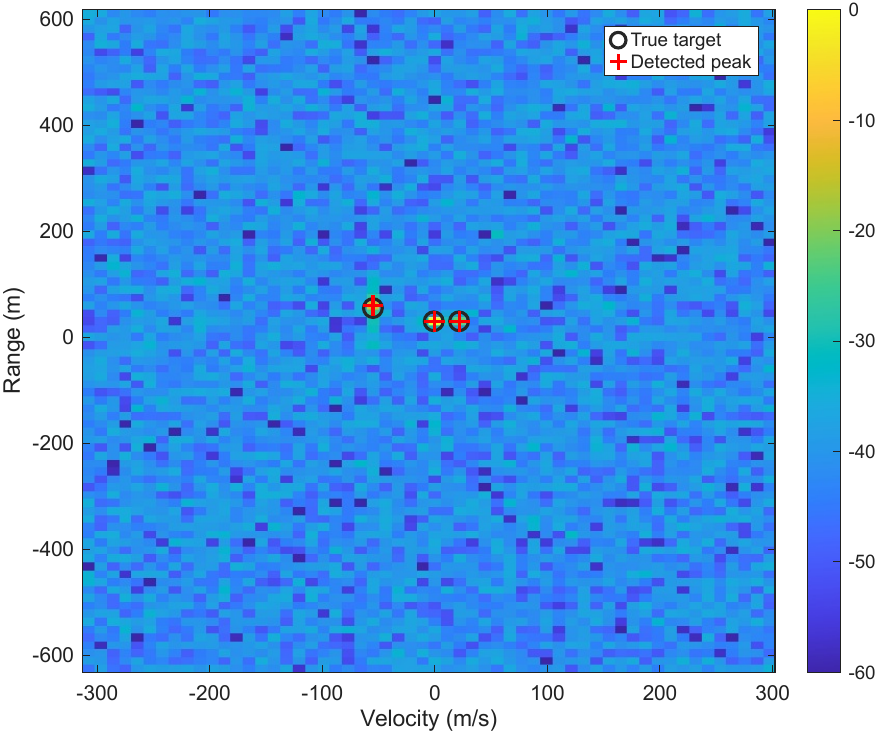}\label{f2c}}
\caption{RD maps a) DMRS3; b) Optimized pattern with two targets; b) Optimized pattern with three targets }\label{fig:RDmaps}
\end{figure*}
This section demonstrates the effectiveness of the proposed RS pattern design. The carrier frequency is set to $f_{\rm c}=26$\,GHz and the subcarrier spacing is $\Delta f=120$kHz. The RS pattern design and sensing processing are performed over a base TF tile comprising $N = 84$ subcarriers and $M = 56$ OFDM symbols.  
The RS density is set to $\theta=1/7$, resulting in $Q=672$ active REs, and the maximum RS-spacing along the time and frequency dimensions are $b_1=8$ OFDM symbols and $b_2=12$ subcarriers, respectively. For Algorithm \ref{alg:design}, the initial temperature is set to $T_0 = 0.1\,\mu_{\mathcal{E}}(\mathcal{S}_{\mathrm{init}})$, where $\mu_{\mathcal{E}}(\mathcal{S}_{\mathrm{init}})$ is the coherence of the augmented initial RS set. The cooling factor is $\gamma = 0.9995$, and each restart performs $I_{\max} = 5000$ RE exchanges. Furthermore, $R = 10$ independent restarts is use and retain the set $\mathcal{S}^*$ that yields the lowest coherence.
Additionally, for Algorithm~\ref{algosbl_siso}, the maximum number of EM iterations $S_{\mathrm{max}}$ and the stopping parameter $\eta$ are set as $50$ and $10^{-5}$, respectively.
The proposed pattern is compared with the 5G NR DMRS3 allocation and a random pattern. All the patterns occupy the same number of REs over the same TF observation interval. The random benchmark is generated subject to the same cardinality and maximum  RS-spacing constraints as the proposed design. The effective complex RCS coefficients are normalized with respect to the first target, such that $|g_1|^2=1$ and $|g_l|^2=10^{(\mathrm{RCS}_l-\mathrm{RCS}_1)/10}$, where the RCS values are expressed in dBsm while range-dependent attenuation is not considered in the simulations.

Fig.~\ref{fig:pattern} compares the DMRS3 and optimized RS allocations. Fig.~\ref{f1a} shows the DMRS3 pattern while Fig. \ref{f1b} represents the optimized pattern. The dark blue bins denote the sensing REs. One can observe that the DMRS3 REs occur at regular intervals in both TF dimensions, while the optimized REs are distributed non-periodically over the TF grid, which is desirable for sparse recovery processing. Both patterns use the same sensing overhead but result in different column correlations in the sensing dictionary. In particular, the mutual coherence is reduced from $1$ for DMRS3 to $0.059$ for the optimized pattern, compared with $0.3281$ for the pattern of \cite{wang2025sensing} under the same simulation settings.

The effect of the reduction in mutual coherence is shown by the RD maps in Fig.~\ref{fig:RDmaps}. Fig. \ref{f2a} illustrates the RD map of the DMRS3 pattern. As expected, the DMRS3 pattern fails to detect multiple targets, and it produces repeated peaks at several locations due to the periodic placement of DMRS3. These ambiguity peaks have magnitudes close to those of the actual targets and result in false detections. However, one can observe from Figs. \ref{f2b} and \ref{f2c} that the optimized pattern removes the periodic replicas and is able to detect the multiple targets efficiently. The proposed pattern spreads the sidelobe energy over the RD plane and provides distinct peaks at the true target locations. The result agrees with the relation between the mutual coherence and the peak sidelobe of the RS-pattern spectrum derived in Section~\ref{sec:framework}.
%.....................
\begin{figure}
\centering
\subfloat[]{\includegraphics[width=0.5\linewidth]{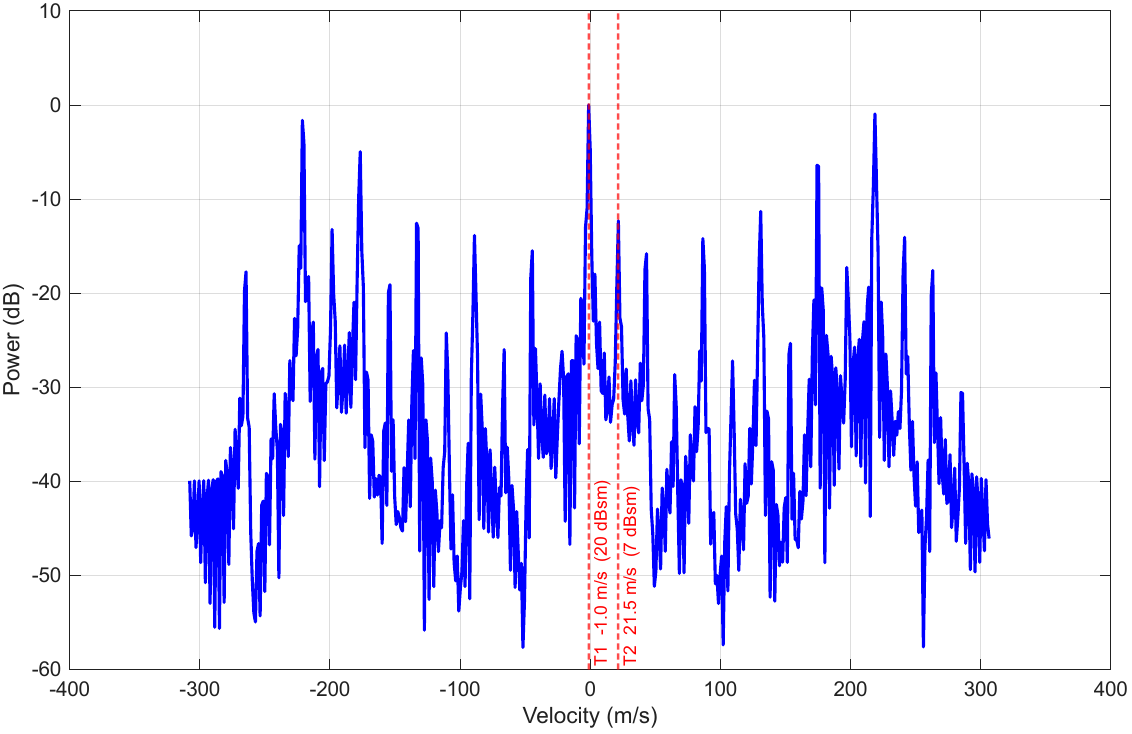}\label{f3a}}
\subfloat[]{\includegraphics[width=0.5\linewidth]{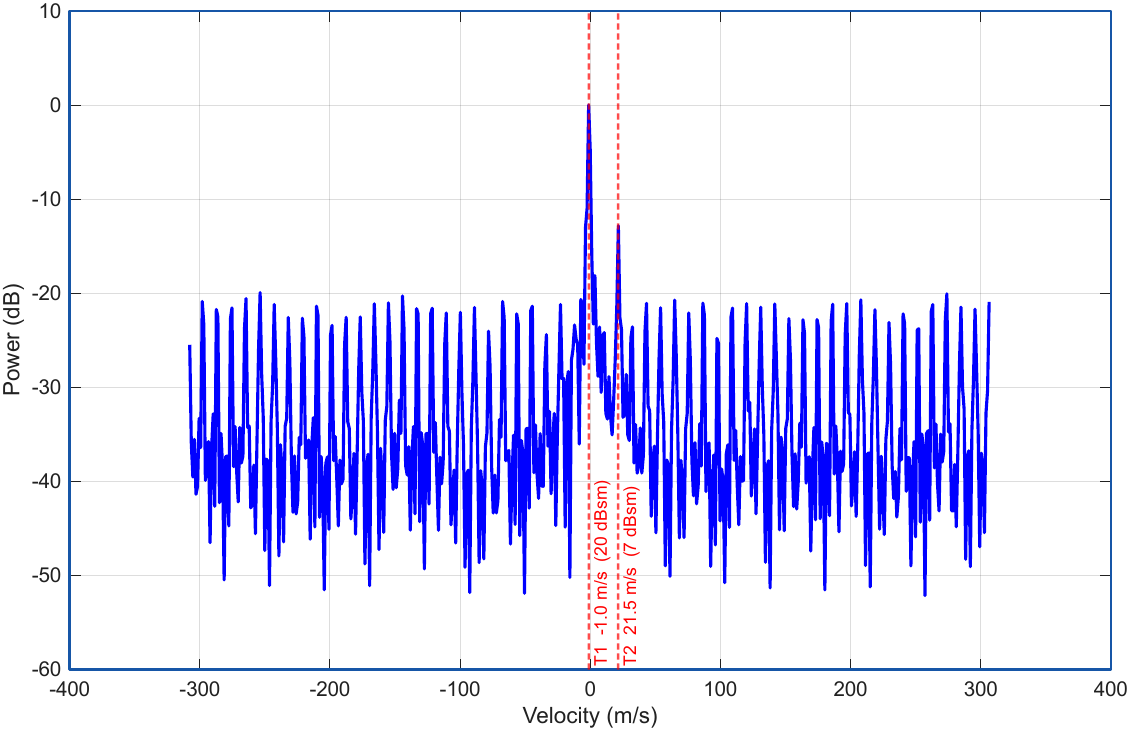}\label{f3b}}
\caption{Power velocity profiles a) DMRS3; b) Optimized }\label{fig:Velocityprofiles}
\end{figure}
Fig. \ref{fig:Velocityprofiles} shows velocity profiles and peak-to-aliasing lobe ratios for DMRS3 and the optimized pattern in a two-target scenario. Two targets with radial velocities $-1$~m/s and $21.5$~m/s and RCS values $20$~dBsm and $7$~dBsm, respectively, are considered. It is evident that for DMRS3, the weak-target response is comparable to the ambiguity sidelobes generated by the strong target. Hence, the weak target cannot be separated reliably. The optimized pattern suppresses these ambiguities and produces two distinguishable peaks at the actual target velocities. This result shows that the improvement is not limited to the value of the coherence metric, but also leads to better target separation.
%..............................
\begin{figure}
\centering
\subfloat[]{\includegraphics[width=0.5\linewidth]{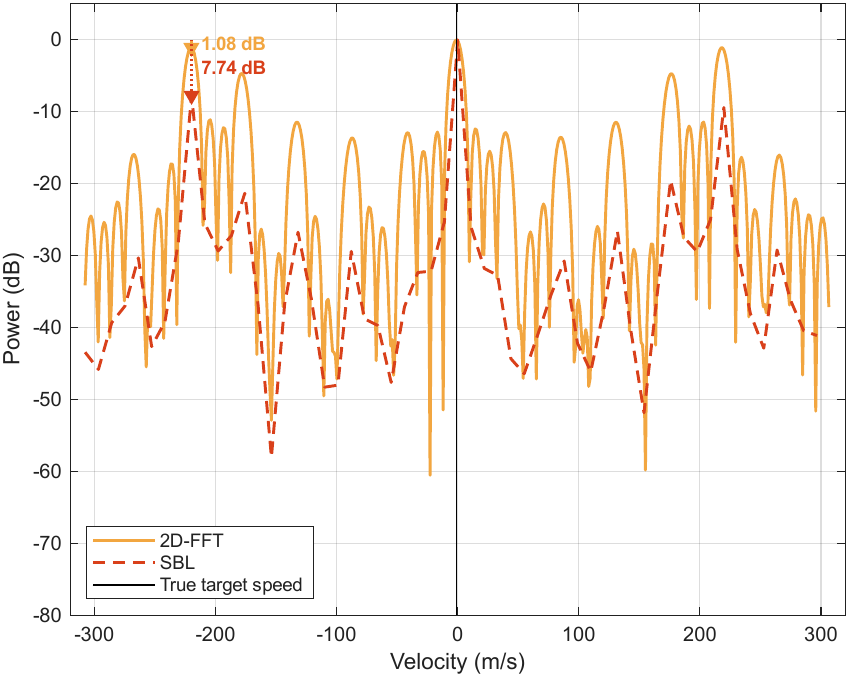}\label{f5a}}
\subfloat[]{\includegraphics[width=0.5\linewidth]{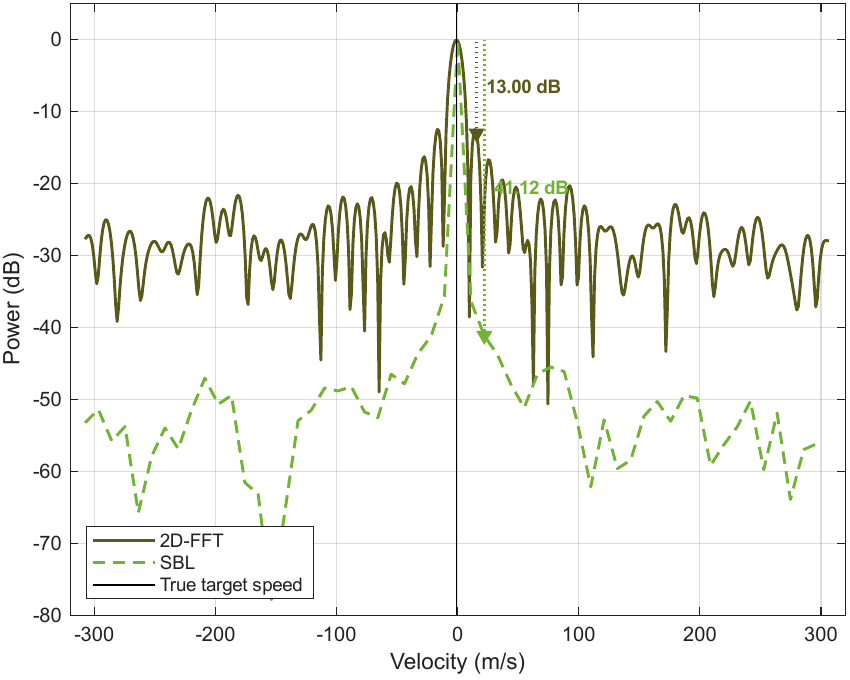}\label{f5b}}
\caption{Aliasing suppression comparison a) DMRS3; b) Optimized pattern }\label{fig:SingleTargetprofiles}
\end{figure}
Fig.~\ref{fig:SingleTargetprofiles} further compares the velocity profiles obtained using the 2D-DFT and SBL under a single-target scenario. In Fig. \ref{f5a} with DMRS3 allocation, both 2D-DFT and SBL suffer from strong ambiguity responses because the corresponding dictionary contains highly correlated columns. The SBL alone cannot remove the ambiguity imposed by the periodic RS support. For the proposed optimized pattern, the peak-to-sidelobe separations obtained using the 2D-DFT and SBL are approximately $13.00$~dB and $41$~dB, respectively. These values are remarkably higher than the corresponding $1$~dB and $7$~dB obtained with DMRS3. Thus, the optimized pattern also enables SBL to exploit the sparsity of the target scene more effectively.
%..............................
\begin{figure}
\centering
\subfloat[]{\includegraphics[width=0.5\linewidth]{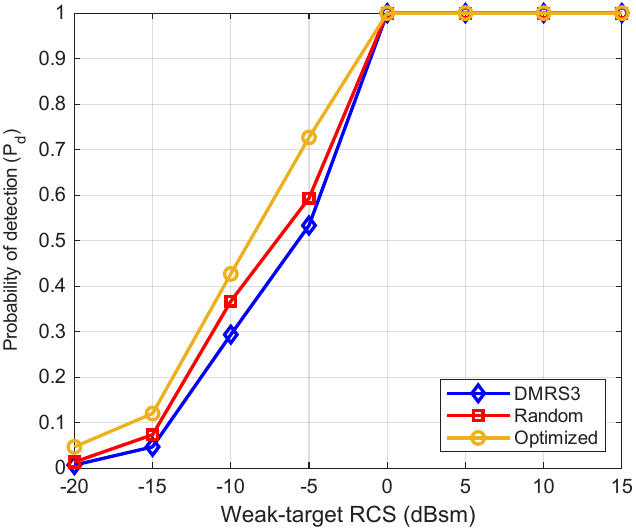}\label{f6a}}
\subfloat[]{\includegraphics[width=0.5\linewidth]{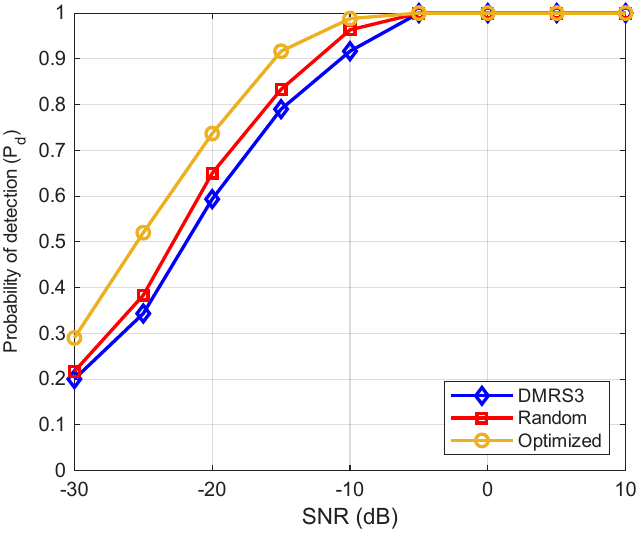}\label{f6b}}
\caption{a) Probability of detection vs. RCS variation of weak target in the presence of a strong target; b) Average probability of detection }\label{figPd_NMSE}
\end{figure}
%Next Figure NMSE
\begin{figure}
\centering
\subfloat[]{\includegraphics[width=0.5\linewidth]{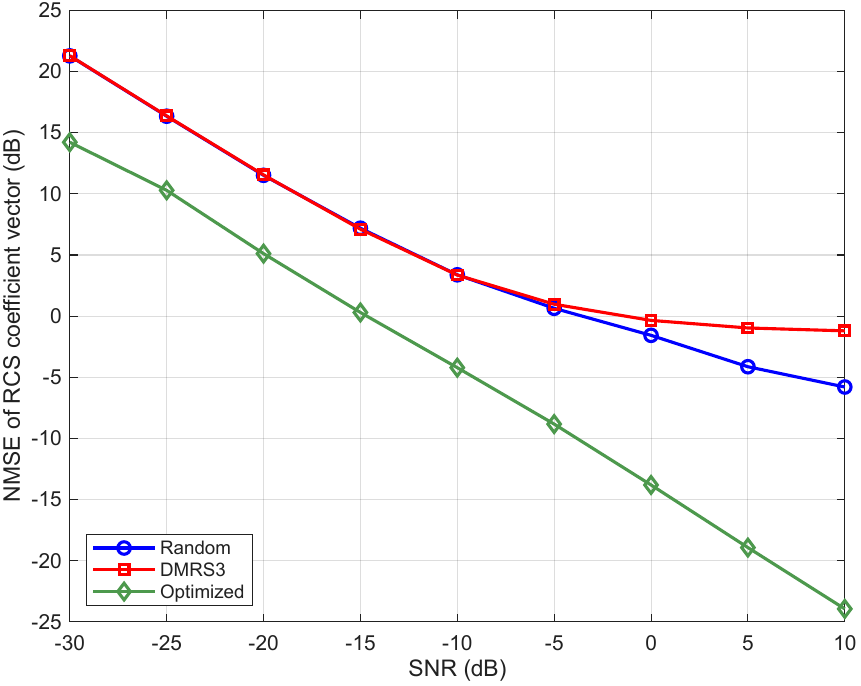}\label{NMSE_RCS}}
\subfloat[]{\includegraphics[width=0.5\linewidth]{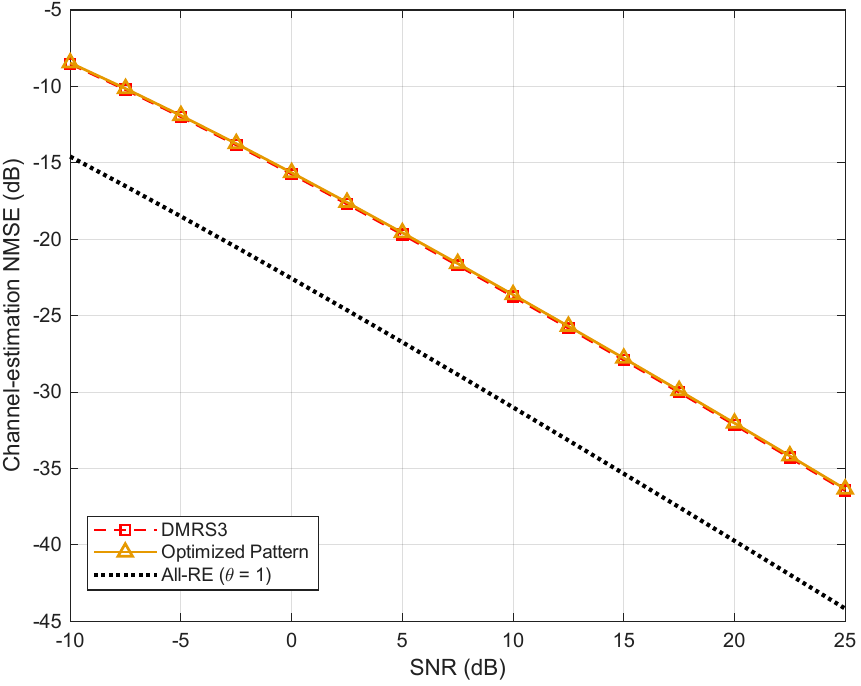}\label{NMSE_Channel}}
\caption{a) RCS NMSE; b) Channel NMSE.}\label{NMSEs}
\end{figure}

Fig. \ref{f6a} compares the probability of detection of weak in the presence of a strong target with different patterns. The results are obtained using the SBL algorithm for all three patterns. The RCS of strong target is $20$~dBsm, while the RCS of the second target is varied from $-20$ to $10$~dBsm. A target is declared to be detected when an estimated peak lies within one DD grid of its true location and exceeds the adopted detection threshold. It can be observed that the detection probability increases with the weak-target RCS for all the patterns. However, the proposed optimized pattern consistently outperforms both the DMRS3 and random benchmarks. It is important to note that the optimized pattern achieves $P_d \approx 0.73$ at a weak-target RCS of $-5$dBsm while for DMRS3 the $P_d$ is approximately $0.5$. Fig. \ref{f6b} evaluates the robustness of the proposed optimized RS pattern across random target scenes, with varying target locations and RCS values. The results are averaged over 500  target scenes realizations. The three targets are randomly distributed within the sensing region and RCS values drawn uniformly between 0 and 20 dBsm. The CFAR threshold is calibrated separately for each pattern to maintain the same nominal false-alarm probability of $P_{\mathrm{FA}} = 10^{-3}$. One can observe that at per RE SNR $-30$dB, the optimized pattern achieves $P_d \approx 0.3$ compared with $0.2$ for DMRS3 and the random pattern. This behavior is consistent with the detection of strong targets, while weak targets remain difficult to distinguish from noise. However, the optimized pattern provides a better performance even at this low SNR. At $-20$ dB, it achieves $P_{\mathrm d}\approx0.74$, whereas the random and DMRS3 patterns attain approximately $0.65$ and $0.59$, respectively. As the SNR increases, the optimized pattern maintains a consistent improvement and reaches $P_{\mathrm d}\approx0.9$ with approximately 5 dB less SNR than DMRS3. These gains are consistent with the lower mutual coherence and reduced ambiguity sidelobes of the optimized pattern. Thus, this once again shows the consistent effectiveness of the optimized pattern across a diverse set of random target scenes.

Fig. \ref{NMSE_RCS} illustrates the normalized mean squared error (NMSE) versus SNR performance of the different patterns for the RCS coefficient vector with SBL. The RCS NMSE is defined as
\begin{equation}
 \mathrm{NMSE}= \frac{\mathbb{E}\!\left[\left\|\widehat{\mathbf{g}} -\mathbf{g}\right\|_2^2\right]}
{\left\|\mathbf{g}\right\|_2^2},
\end{equation}
where $\mathbf{g}$ and $\widehat{\mathbf{g}}$ denote the true and estimated RCS coefficient vectors, respectively. One can observe that the proposed optimized pattern with the BL-based sparse estimation technique results in improved performance over DMRS3 and random patterns. The optimized pattern yields the lowest NMSE over the entire SNR range. The improvement increases with SNR because the estimation error of the random and DMRS3 patterns becomes increasingly governed by dictionary correlation rather than additive noise. The result confirms that reducing the largest off-diagonal entry of the Gram matrix improves the estimation of the target coefficients. This once again proves the robustness of the proposed optimized pattern.
Fig.~\ref{NMSE_Channel} illustrates the channel estimation NMSE versus the SNR using the LMMSE estimator. The DMRS3 and proposed patterns, both having an RS density of $\theta=1/7$, achieve nearly identical NMSE. One can observe that the optimized and DMRS3 patterns achieve nearly identical LMMSE channel-estimation NMSE at the same RS density. Thus, the proposed RS pattern improves sensing performance while maintaining nearly the same channel-estimation NMSE as DMRS3. The all-RE configuration $\theta=1$ provides lower NMSE owing to its denser channel sampling at the expense of higher RS overhead.

\begin{figure}
\centering
\subfloat[]{\includegraphics[width=0.5\linewidth]{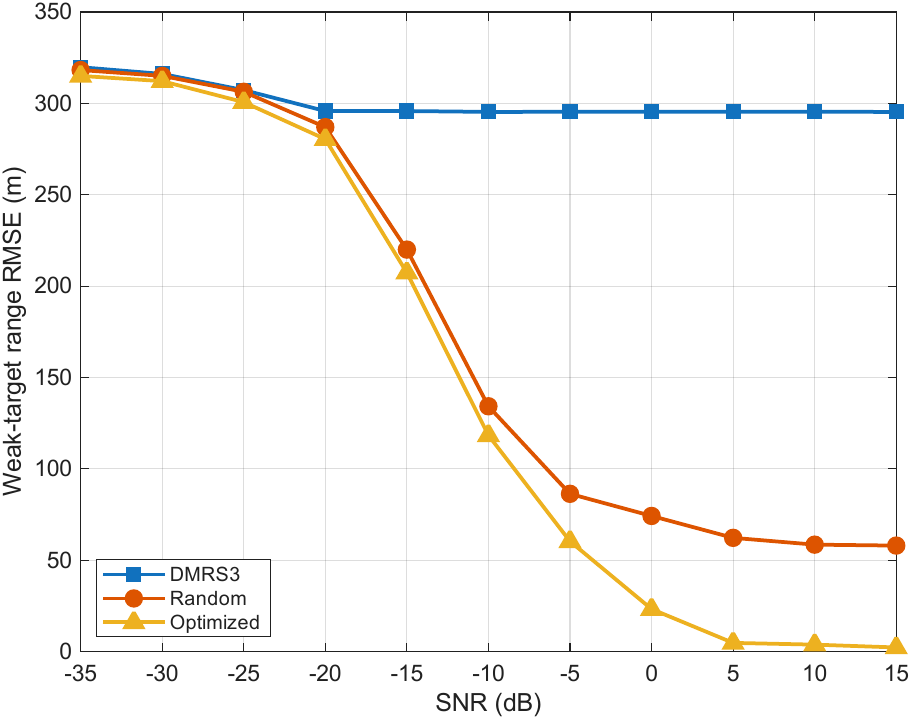}\label{RMSE_Range}}
\subfloat[]{\includegraphics[width=0.5\linewidth]{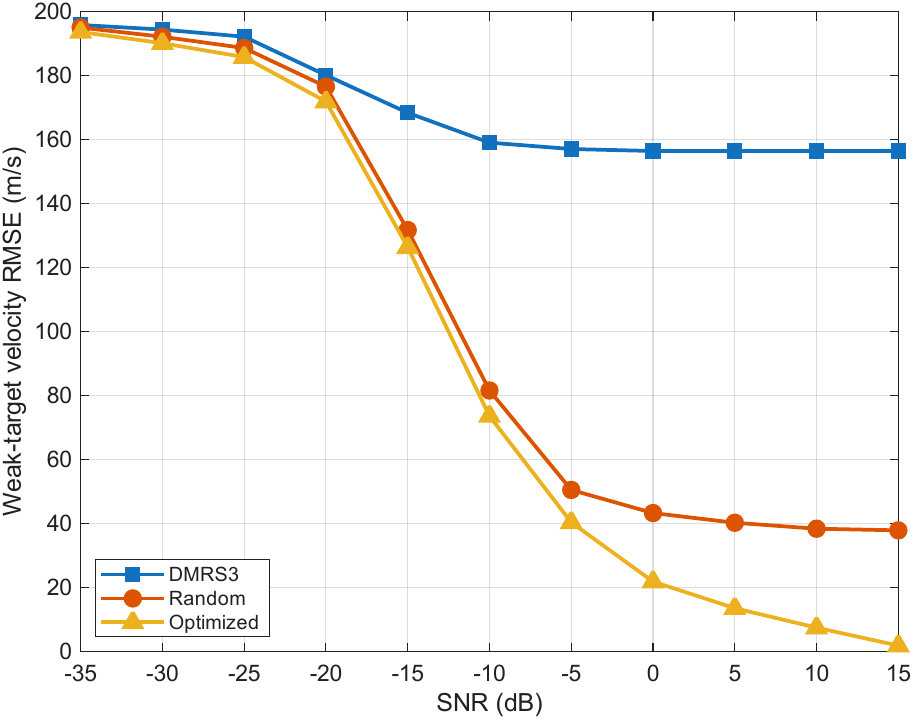}\label{RMSE_Velocity}}
\caption{a) Range RMSE; b) Velocity RMSE. }\label{RMSEs}
\end{figure}

Fig. \ref{RMSEs} presents the weak-target range and velocity RMSE for the DMRS3, random, and optimized patterns. Two targets with RCS values of $20$ and $10$ dBsm are considered. The false-alarm probability is fixed at $P_{FA}=10^{-3}$ and results are averaged over $N_{\text{mc}} = 1000$ Monte Carlo iterations. For the range estimation, both targets are placed at $0$ m/s while their ranges are drawn randomly from the interval $(0\leq R<1250)$ m. For velocity estimation, both targets are located at $R=30$ m, and their velocities are drawn randomly within $-308\leq v<308$ m/s.  The range RMSE for the weak target is defined as
\begin{equation}
\text{RMSE}_{R} = \sqrt{\frac{1}{N_{\text{mc}}} \sum_{n=1}^{N_{\text{mc}}} \left( \hat{R}^{(n)} - R^{(n)} \right)^2},
\label{rmse_range_err}
\end{equation}
where $N_{\text{mc}}$ denotes the Monte Carlo trials, $R^{(n)}$ and $\hat{R}^{(n)}$ denote the true and estimated range of the weak target in the $n$th MC iteration, respectively. On the other hand, the velocity RMSE is given as
\begin{equation}
\text{RMSE}_{V} = \sqrt{\frac{1}{N_{\text{mc}}} \sum_{n=1}^{N_{\text{mc}}} \left( \hat{V}^{(n)} - V^{(n)} \right)^2},
\label{rmse_vel_err}
\end{equation}
where $V^{(n)}$ and $\hat{V}^{(n)}$ denote the true and estimated velocity of the weak target.
Note that we consider the per-RE SNR of the weak target as $\text{SNR}=\frac{P\left|g_{\text{weak}}\right|^{2}}{\sigma^{2}}$, where $P$ is the transmit power, and $g_{\mathrm{weak}}$ is the complex amplitude of the weak target. The results are obtained using the 2D-FFT-based periodogram.

Fig. \ref{RMSE_Range} shows the weak-target range RMSE. One can observe that at low SNR from $-35$ to $-20$ dB, all three patterns result in high RMSE values, because the weak target is not yet detectable.
%RMSE Figures
%..............................
At low SNR, noise and target-induced ambiguity responses frequently lead to incorrect peak selection, resulting in large range-estimation errors. The resulting RMSE depends on the target distribution, the searched range interval, and the peak-selection and association procedures. As the SNR increases, the optimized pattern suppresses grating lobes and improves the probability of selecting the weak-target response.

As SNR increases, the optimized pattern results in improved estimation accuracy. It is important to note that the DMRS3 pattern range RMSE remains flat at every SNR. This flatness is a structural consequence of the DMRS3 pattern ambiguity function. Due to its comb-2 structure, DMRS3 generates full-magnitude range grating lobes at deterministic offsets of multiples of $c/4\Delta f = 625$ m for $\Delta f = 120$ KHz, from the strong target. The full-magnitude grating lobes prevent unique range identification over the complete range period and cause ambiguity responses to be selected in place of the weak-target response, producing persistent estimation errors as the noise power decreases.
% Next figure.....................
\begin{figure}[t]
    \centering
\includegraphics[scale=0.5]{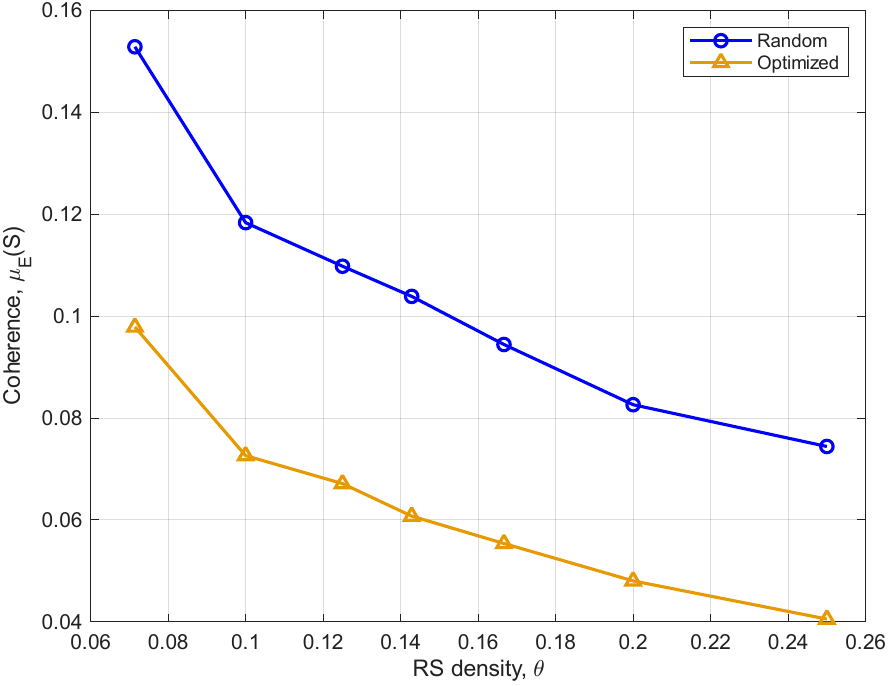} % No need to specify the full path
    \caption{Mutual coherence versus RS density}
    \label{fig:coherence_density}
\end{figure}
% Next figure.....................
\begin{figure}[h]
    \centering
\includegraphics[scale=0.5]{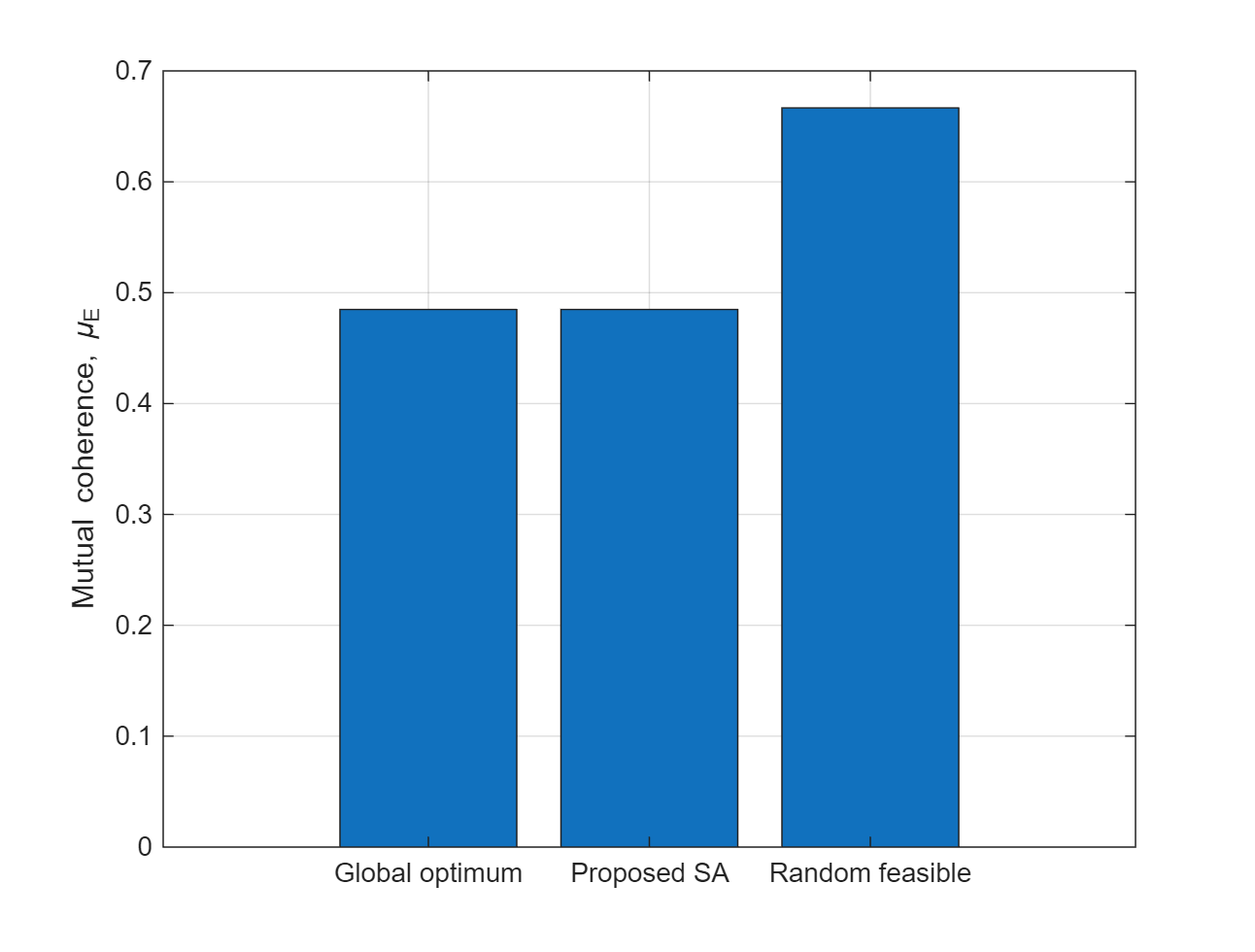} % No need to specify the full path
    \caption{Validation of the proposed SA against exhaustive search}
    \label{fig:exhaustive_validation}
\end{figure}

This is due to its grating lobes, which are equal in magnitude to the main lobe, the weak target is never detected. A similar behavior is observed for velocity RMSE in Fig. \ref{RMSE_Velocity}. One can observe that as the SNR increases, the optimized pattern yields the lowest velocity RMSE. The persistent DMRS3 errors are once again due to Doppler grating lobes, which produce stronger peaks than the weak-target response even as noise decreases. These results reiterate the sidelobe-energy redistribution efficacy discussed in Section III-A. By \mbox{Corollary 1}, the integrated sidelobe energy is fixed for a given number of RSs. Therefore, minimizing the eq. \eqref{eq:mupsl} suppresses the largest ambiguity peaks through redistribution of this energy. Thus, the optimized pattern reduces the selection of a strong target ambiguity peak in place of the weak target by suppressing the grating lobes and strong sidelobes, which results in a lower RMSE.

Fig.~\ref{fig:coherence_density} plots the mutual coherence as a function of the RS density. The coherence decreases as more REs are assigned to sensing because the additional samples reduce the largest correlation between distinct sensing dictionary columns. The optimized pattern provides a lower coherence than the random pattern over the entire density range. For example, at $\theta=0.25$, the optimized and random patterns attain coherence values of approximately $0.04$ and $0.074$, respectively. Thus, the proposed design remains effective over different sensing overheads and provides less coherence than an unconstrained random pattern. Fig. \ref{fig:exhaustive_validation} illustrates the performance of the SA algorithm against the exhaustive search. A reduced-dimensional configuration with $N = 6$, $M = 4$, $Q = 6$, $b_1 = 2$, and $b_2 = 3$ is considered for which the exhaustive enumeration over $\binom{NM}{Q}=\binom{24}{6}=134{,}596$ RS patterns is computationally feasible. It is shown that the proposed SA-based design achieves $\mu_E\approx0.484$, equal to that of the exhaustive search. On the other hand, the feasible random pattern yields $\mu_E\approx0.667$. Thus, for the considered configuration, the proposed SA attains the global optimum and reduces the mutual coherence by approximately $27.4\%$ relative to the random pattern. This result provides numerical evidence of the effectiveness of the proposed SA-based pattern design.
\section{Conclusions}
\label{sec:conclusion}
An RS pattern-design framework was developed for multi-target sensing in OFDM-based ISAC systems. Initially, a sparse DD sensing model was formulated, and the equivalence between the mutual coherence of the sensing dictionary and the normalized peak sidelobe of the RS-pattern spectrum was derived. Furthermore, the integrated sidelobe energy was shown to remain identical for patterns occupying the same number of REs. Thus, the proposed design minimizes the largest sidelobe magnitude by redistributing this energy. Next, maximum RS-spacing constraints were imposed along the TF dimensions to limit RS-free intervals. A feasible initial RS set was constructed to satisfy these constraints, followed by minimum-redundancy augmentation to attain the RS density. Subsequently, an SA-based RE exchange procedure was developed to refine the pattern through incremental spectrum updates, avoiding construction of the complete sensing dictionary. SBL was employed for sparse target parameter estimation using the resulting RS allocation. Our simulation results demonstrated lower mutual coherence than DMRS3, suppression of grating lobes, and reduced ambiguity sidelobes. These improvements increased the probability of detecting weak targets in the presence of strong targets and reduced the RCS coefficient estimation NMSE compared with DMRS3 and random patterns at the same RS density.
\bibliographystyle{IEEEtran}
\bibliography{MyRef}
\end{document}